\pdfoutput=1
\documentclass[a4paper, 11pt]{article}

\usepackage[dvipsnames]{xcolor}
\usepackage{jheppub}

\makeatletter  %%%MHV to remove JHEP Header
\gdef\@fpheader{}  %%%MHV to remove JHEP Header
\makeatother %%%MHV to remove JHEP Header

\usepackage[T1]{fontenc}
\usepackage{lmodern}
\usepackage{mathptmx}

\usepackage{amsmath,amssymb,amsthm,amsfonts}
\usepackage{physics}
\usepackage{slashed}
\usepackage{mathrsfs}
\usepackage{bm}
\usepackage{accents}
\usepackage{cancel}
\usepackage{stmaryrd}
\usepackage{ragged2e}
\usepackage{etoolbox}

\hypersetup{
    linktoc=all,
    colorlinks,
    linkcolor={palatinateblue},
    citecolor={brightpink},
    urlcolor={amaranth}
}

\definecolor{palatinateblue}{rgb}{0.15, 0.23, 0.89}
\definecolor{brightpink}{rgb}{1.0, 0.0, 0.5}
\definecolor{amaranth}{rgb}{0.9, 0.17, 0.31}
\usepackage[most]{tcolorbox}

\tcbset{highlight math style={left=02mm,right=02mm,top=02mm,bottom=02mm}} %MHV make box for equations
\usepackage{empheq}

\newcommand\inbox[1]{\tcbset{fonttitle=\scriptsize} \tcboxmath[colback=white,colframe=black!70]{#1}}

\makeatletter \@addtoreset{equation}{section}

\makeatother
\usepackage{orcidlink}
\begin{document}

\newcommand{\mytitle}{\fontsize{16.5}{\baselineskip}\selectfont\center{On Geometric Aspects of Null-Boundary Solution Space of TMG}}

\title{{\mytitle}}
\author[]{Mahdi~Golshani\,\orcidlink{0009-0001-9648-8412}}

\affiliation{Department of Physics, Institute for Advanced Studies in Basic Sciences (IASBS),\\
P.O. Box 45137-66731, Zanjan, Iran}
\emailAdd{mahdig@iasbs.ac.ir}

\abstract{We study the set of all solutions to three-dimensional Topologically Massive Gravity (TMG)  with a null boundary, the solution phase space (SPS) of TMG, with an emphasis on its geometric aspects. This SPS consists of two branches: the vanishing Cotton tensor (VCT) branch and the non-vanishing Cotton tensor (NVCT) branch. The former involves only boundary modes, while the latter also has a bulk mode associated with the single polarization of the massive graviton of the theory. We study the integrability of the surface charges spanning the boundary part of the SPS using the (dual)-Frobenius theorem over the SPS. We show that non-integrability may be attributed to a non-vanishing torsion of a connection in the SPS, such that in the VCT branch the torsion vanishes and there exists an integrable slicing, whereas in the NVCT branch the SPS connection acquires a non-zero torsion proportional to the bulk mode (the radiative flux), obstructing the existence of an integrable slicing. These results establish SPS Frobenius geometry as a slicing-independent probe of radiation in higher-derivative gravity and open a direct path toward linking torsion obstructions to null-surface entropy production.}
\maketitle
%%%%%%%%%%%%%%%%%%%%%%%%%%%%%%%%%%%%%%%%%%%%%%%%%%%%%%%%%%%%%%%%%%%%%%%%

%%%%%%%%%%%%%%%%%%%%%%%%%%%%%%%%%%%%%%%%%%%%%%%%%%%%%%%%%%%%%%%%
\section{Introduction}
\label{sec:intro}

Asymptotic and boundary symmetries play a central role in studying the classical and semiclassical structure of gravitational theories. Beginning with the Bondi--Metzner--Sachs (BMS) symmetry at null infinity \cite{Bondi:1962px,Sachs:1962wk} and the Brown--Henneaux Virasoro algebra in $\mathrm{AdS}_3$ \cite{Brown:1986nw}, these ideas have been extended to generic codimension-one null boundaries, including black hole horizons and causal diamonds \cite{Donnay:2015abr,Hawking:2016msc,Afshar:2016wfy,Chandrasekaran:2018aop,Grumiller:2019fmp,Adami:2020ugu,Grumiller:2020vvv}. In the covariant phase-space formalism (CPSF) \cite{Crnkovic:1987tz,Lee:1990nz,Wald:1993nt,Iyer:1994ys,Anderson:1992kla,Barnich:2001jy,Harlow:2019yfa,Compere:2018aar}, a symmetry generator $\xi$ preserving the boundary conditions induces a surface-charge variation $\slashed{\delta}Q(\xi)$, which is a one-form on the solution phase space (SPS). When radiation or matter flux passes through the boundary, $\slashed{\delta}Q(\xi)$ is generally not exact on the SPS, so the standard Wald--Zoupas integrability criterion \cite{Wald:1999wa} fails.

Diagnosing physical radiation from surface-charge variations alone, however, is famously subtle and often misleading. Because $\slashed{\delta}Q(\xi)$ depends both on how the symmetry parameters are sliced across the SPS---that is, which field-dependent combinations of the parameters are held fixed under $\delta$---and on the $Y$-freedom/ambiguity of the symplectic potential \cite{Adami:2020uwd,Ruzziconi:2020wrb,Adami:2021nnf,Freidel:2021dxw,Ciambelli:2021nmv,Speranza:2022lxr,Ciambelli:2024vhy}, an integrable system can easily appear non-integrable in an unadapted frame. In fact, without a slicing-independent diagnostic, an observer working in a generic parametrization cannot immediately tell whether a non-exact charge variation signals genuine gravitational waves crossing the boundary, an unadapted choice of SPS slicing, or merely a field-space coordinate artifact (``fake flux''). Resolving this freedom/ambiguity is essential not only for classifying soft versus hard degrees of freedom and defining conserved charges in leaky gravitational subsystems, but also for identifying when a boundary behaves as a closed equilibrium system as opposed to an open, dissipative thermodynamic system.

To separate such slicing-dependent artifacts from genuine radiative obstructions, Ref.~\cite{Golshani:2026lvc} (building on \cite{Adami:2024gdx,Golshani:2024fry}) developed a geometric description directly on the SPS. Expanding $\slashed{\delta}Q(\xi)$ in a local coframe of charge-aspect one-forms $\beta_a$, one writes an SPS Cartan structure equation $\delta\beta_a = A_a{}^b\curlywedge\beta_b + F_a$, where $\curlywedge$ is the field-space wedge product, $A_a{}^b$ is the SPS connection, and $F_a$ is the torsion two-form. Local integrability of the charge distribution is then governed by the dual-Frobenius condition $\delta\beta_a\curlywedge\mathcal{B}=0$, with $\mathcal{B}:=\beta_1\curlywedge\cdots\curlywedge\beta_n$. When this condition holds, the torsion vanishes, and any non-closure of $\beta_a$ comes purely from a flat connection; when it fails, no invertible change of frame can eliminate the non-integrable flux.

Three-dimensional Topologically Massive Gravity (TMG) \cite{Deser:1982vy,Deser:1981wh} provides a natural and  illuminating setting to examine this distinction. Whereas three-dimensional Einstein gravity has no local bulk modes---so its null-boundary charges can always be made integrable by an appropriate slicing \cite{Adami:2020ugu,Adami:2021nnf}---and four-dimensional general relativity involves two nonlinear radiative polarizations accompanied by nontrivial transverse tensor structures, the gravitational Chern--Simons term in TMG introduces a single parity-odd, chiral massive graviton \cite{Li:2008dq,Hotta:2008yq,Compere:2008cv,Henneaux:2009pw,Blagojevic:2008bn,Henneaux:2010fy}. On a generic null boundary, the TMG solution space splits into two branches \cite{Adami:2021sko}: the vanishing-Cotton-tensor (VCT) sector ($C_{\mu\nu}=0$), which reproduces locally $\mathrm{AdS}_3$ Einstein geometries parametrized by three boundary functions, and the non-vanishing-Cotton-tensor (NVCT) sector ($C_{\mu\nu}\neq 0$), which introduces a fourth independent boundary function---encoded in $T_{ll}$, or equivalently the chiral massive news $N$---describing the propagating massive mode. Moreover, the Chern--Simons term is non-covariant under diffeomorphisms and requires fixing a specific $Y$-freedom/ambiguity in the symplectic potential \cite{Tachikawa:2006sz,Miskovic:2009kr,Kim:2013cor,Adami:2021sko}, making TMG a particular higher-derivative model where slicing freedom/ambiguity, corner symplectic ambiguities, and genuine bulk radiation coexist.

This setting motivates a sharp central question: \emph{In a higher-derivative theory such as TMG at a generic null boundary, how can one separate---in a slicing-independent manner---apparent non-integrability induced by slicing freedom/ambiguity (symmetry-parameter slicing) and Chern--Simons $Y$-freedom/ambiguity from the irreducible obstruction produced by the propagating massive graviton, and does the resulting geometric obstruction faithfully characterize a genuine bulk mode?} In this paper, we provide an affirmative and explicit answer by applying the SPS Cartan and Frobenius geometry of \cite{Golshani:2026lvc} directly to the null-boundary surface charges of TMG in the original $(Y,T,W)$ symmetry-parameter basis of \cite{Adami:2021sko}.
This framework applies within a concisely defined class of admissible $Y^{\mu\nu}$, yielding a well-defined, non-degenerate corner coframe. While the explicit expression of charges and their separation depends on the choice of $Y$, the Frobenius test remains applicable, and the dual-Frobenius criterion cleanly separates the non-radiative and radiative sectors irrespective of the adapted slicing:
\begin{itemize}
    \item In the VCT sector, despite the non-closure of $\beta_2^{\mathrm{VCT}}$ in the $(Y,T,W)$ frame, all three Frobenius conditions $\delta\beta_a^{\mathrm{VCT}}\curlywedge\mathcal{B}_{\mathrm{VCT}}=0$ hold identically. We compute the resulting flat, pure-gauge SPS connection $A_a{}^b$ and invertible frame matrix $\Lambda_a{}^b$ explicitly, construct the exact local coframe algebraically, and recover the integrable $(\widehat{Y},\widehat{W},\widehat{T})$ slicing and exact charge $Q_{\mathrm{VCT}}^{\mathrm{I}}(\xi)$ of \cite{Adami:2021sko} via angular integration by parts in $\phi$.
    \item In the NVCT sector, two of the charge aspects remain closed ($\delta\beta_1^{\mathrm{NVCT}}=\delta\beta_3^{\mathrm{NVCT}}=0$), whereas the second Frobenius condition fails ($\delta\beta_2^{\mathrm{NVCT}}\curlywedge\mathcal{B}_{\mathrm{NVCT}}\neq 0$) whenever the chiral massive news $N$ is non-zero. We extract the corresponding non-vanishing SPS torsion two-form $F_2^{\mathrm{NVCT}}$ explicitly, demonstrating that the irreducible flux $\mathcal{F}_{\mathrm{NVCT}}(\xi)$ disappears if and only if $N=0$. Furthermore, we review the symmetry variation $\delta_\xi N$ from \cite{Taghiloo:2022hxc}, which is strictly homogeneous in $N$, confirming that the torsion obstruction reflects a genuine propagating bulk mode that can neither be created nor eliminated by boundary diffeomorphisms.
\end{itemize}

The paper is organized as follows. In Section~\ref{sec:TMG}, we review the action, equations of motion, covariant phase-space structure, diffeomorphism non-covariance, and $Y$-freedom/ambiguity of TMG, and we write the near-null-boundary charge variations in the $(Y,T,W)$ basis for both the VCT and NVCT sectors, together with the symmetry transformation and homogeneity of the chiral massive news. In Section~\ref{sec:SPS_geometry}, we summarize the geometric SPS framework of \cite{Golshani:2026lvc}, including charge-aspect coframes, the Cartan structure equation, the dual-Frobenius criterion, frame transformations, and the distinction between fake and genuine fluxes. Section~\ref{sec:TMG_Frobenius} applies this formalism to the VCT and NVCT sectors of TMG, computing the explicit connection and torsion, deriving the integrable VCT slicing, and isolating the torsion-induced flux in the NVCT branch. We conclude with a narrative discussion of the physical implications---including potential ties to null-surface entropy production and the Second Law of Thermodynamics---and an outlook in Section~\ref{sec:discussion}, while Appendix~\ref{app:CS_covariance} collects the explicit verification of covariance and curl-independence for the Chern--Simons charge potential.

%%%%%%%%%%%%%%%%%%%%%%%%%%%%%%%%%%%%%%%%%%%%%%%%%%%%%%%%%%%%%%%%%%%%%%%%%%%%%%%%%%
\section{Topologically Massive Gravity}
\label{sec:TMG}
%%%%%%%%%%%%%%%%%%%%%%%%%%%%%%%%%%%%%%%%%%%%%%%%%%%%%%%%%%%%%%%%%%%%%%%%%%%%%%%%
In this section, we review the features of Topologically Massive Gravity (TMG) relevant to the integrability of null-boundary surface charges. We first summarize the action, equations of motion, and covariant phase-space structure, giving a self-contained treatment of the non-covariance of the gravitational Chern--Simons term, the treatment of field-dependent diffeomorphisms, and the impact of the symplectic-potential $Y$-freedom/ambiguity on surface-charge variations. We then present the near-null-boundary geometry and collect the charge variations in the vanishing-Cotton-tensor (VCT) and non-vanishing-Cotton-tensor (NVCT) sectors following \cite{Adami:2021sko}, expressed in the original $(Y,T,W)$ symmetry-parameter basis for the geometric analysis of Section~\ref{sec:TMG_Frobenius}, and review the homogeneous symmetry transformation of the chiral massive news.

\subsection{Action, Equations of Motion, and Covariant Phase Space}
\label{subsec:TMG_action_charges}

We consider three-dimensional Topologically Massive Gravity \cite{Deser:1982vy,Deser:1981wh} with a negative cosmological constant, $\Lambda=-1/l^2$, described by the Einstein--Hilbert action supplemented by a gravitational Chern--Simons term,
\begin{equation}
\label{eq:TMG_action}
    S[g]=\int_{\mathcal M}\dd^3x\,\mathcal L[g],
    \qquad
    \mathcal L[g]=\frac{\sqrt{-g}}{16\pi G}\left(R+\frac{2}{l^2}+\frac{1}{\mu}\mathcal L_{\mathrm{CS}}\right).
\end{equation}
Here, $G$ is Newton's constant, $l$ is the AdS radius, and $\mu$ is the topological mass parameter. The gravitational Chern--Simons Lagrangian is
\begin{equation}
\label{eq:TMG_CS}
    \mathcal L_{\mathrm{CS}}=\frac{1}{2}\epsilon^{\mu\nu\rho}\left(\Gamma^\alpha_{\mu\beta}\partial_\nu\Gamma^\beta_{\rho\alpha}+\frac{2}{3}\Gamma^\alpha_{\mu\beta}\Gamma^\beta_{\nu\gamma}\Gamma^\gamma_{\rho\alpha}\right),
\end{equation}
where $\Gamma^\alpha_{\mu\nu}$ denotes the Levi-Civita connection and $\epsilon^{\mu\nu\rho}$ is the Levi-Civita tensor, so that $\sqrt{-g}\,\epsilon^{\mu\nu\rho}$ is a metric-independent tensor density. We follow the orientation conventions of \cite{Adami:2021sko}.

In the covariant phase-space formalism \cite{Crnkovic:1987tz,Lee:1990nz,Iyer:1994ys,Harlow:2019yfa}, the first variation of the action density takes the form
\begin{equation}
\label{eq:TMG_variation}
    \delta\mathcal L=-\frac{\sqrt{-g}}{16\pi G}E^{\mu\nu}\delta g_{\mu\nu}+\partial_\mu\Theta^\mu[\delta g;g],
\end{equation}
where $E^{\mu\nu}=0$ gives the equations of motion and $\Theta^\mu$ is the symplectic potential. The field equations read
\begin{equation}
\label{eq:TMG_EOM}
    E_{\mu\nu}:=G_{\mu\nu}-\frac{1}{l^2}g_{\mu\nu}+\frac{1}{\mu}C_{\mu\nu}=0,
\end{equation}
where the Cotton tensor is defined by
\begin{equation}
\label{eq:TMG_Cotton}
    C_{\mu\nu}=\epsilon_\mu{}^{\alpha\beta}\nabla_\alpha\left(R_{\beta\nu}-\frac{1}{4}g_{\beta\nu}R\right).
\end{equation}
In three dimensions, $C_{\mu\nu}$ is symmetric, traceless, and covariantly conserved, and its vanishing characterizes local conformal flatness. Taking the trace of \eqref{eq:TMG_EOM} yields $R=-6/l^2$.

It is convenient to introduce the shifted Ricci tensor
\begin{equation}
\label{eq:TMG_T_tensor}
    T_{\mu\nu}:=R_{\mu\nu}+\frac{2}{l^2}g_{\mu\nu},
\end{equation}
in terms of which the equations of motion \eqref{eq:TMG_EOM} take the compact form
\begin{equation}
\label{eq:TMG_operator_EOM}
    \mathcal D^\mu{}_\beta T^\beta{}_\nu=0,
    \qquad
    \mathcal D^\mu{}_\nu:=\delta^\mu{}_\nu+\frac{1}{\mu}\epsilon^{\mu\alpha}{}_\nu\nabla_\alpha.
\end{equation}
On shell, $T_{\mu\nu}$ is traceless and divergence-free. As we will see below, its null-frame components cleanly separate the boundary data from the propagating bulk degree of freedom.

Writing
\[
h_{\mu\nu}:=\delta g_{\mu\nu}, \qquad h^{\mu\nu}:=g^{\mu\alpha}g^{\nu\beta}h_{\alpha\beta}=-\delta(g^{\mu\nu}), \qquad h:=g^{\mu\nu}h_{\mu\nu},
\]
the symplectic potential contains both Einstein--Hilbert and gravitational Chern--Simons contributions:
\begin{equation}
\label{eq:TMG_symplectic_potential}
    \Theta^\mu[\delta g;g]=\frac{\sqrt{-g}}{16\pi G}\Bigg[\nabla_\alpha h^{\mu\alpha}-\nabla^\mu h+\frac{1}{2\mu}\epsilon^{\lambda\mu\nu}\left(\Gamma^\alpha_{\lambda\beta}\delta\Gamma^\beta_{\nu\alpha}-2R^\alpha{}_\lambda\delta g_{\alpha\nu}\right)\Bigg].
\end{equation}
Here we have kept the standard Lee--Wald boundary term \cite{Lee:1990nz,Iyer:1994ys} for the Einstein--Hilbert sector, while the Chern--Simons piece arises directly from integrating by parts the $\delta\Gamma^\beta_{\nu\alpha}$ variations in $\delta\bigl(\frac{\sqrt{-g}}{16\pi G\mu}\mathcal{L}_{\mathrm{CS}}\bigr)$, using the three-dimensional Riemann-tensor decomposition in terms of the Schouten tensor.

Because of the explicit connection dependence in the Chern--Simons piece, $\Theta^\mu$ is not a covariant vector density under diffeomorphisms. To make this non-covariance completely precise, let $\delta_\xi$ denote the field-space variation induced by an infinitesimal diffeomorphism $\xi^\mu$ at fixed spacetime coordinates (so that $[\delta_\xi,\partial_\nu]=0$ and $\delta_\xi g_{\mu\nu}=\mathcal{L}_\xi g_{\mu\nu}$), and let $\mathcal{L}_\xi$ denote the formal Lie derivative acting on each object according to its tensorial index structure (with $\sqrt{-g}$ carrying density weight $+1$). While the metric, Riemann, Ricci, and Schouten tensors transform covariantly ($\delta_\xi = \mathcal{L}_\xi$), the Levi-Civita connection acquires an inhomogeneous second-derivative shift,
\begin{equation}
\label{eq:TMG_Delta_Gamma}
    \Delta_\xi\Gamma^\alpha_{\lambda\beta}:=(\delta_\xi-\mathcal{L}_\xi)\Gamma^\alpha_{\lambda\beta}=\partial_\lambda\partial_\beta\xi^\alpha.
\end{equation}
Meanwhile, $\delta\Gamma^\alpha_{\lambda\beta}$ is a genuine tensor, so $\Delta_\xi(\delta\Gamma^\alpha_{\lambda\beta})=0$ when $\delta_\xi$ acts at fixed $\xi$ (i.e.\ $\delta_\xi(\delta g)=\mathcal{L}_\xi\delta g$). Consequently, under a diffeomorphism generated by $\xi^\mu$, $\Theta^\mu$ transforms as \cite{Adami:2021sko}
\begin{equation}
\label{eq:TMG_non_covariant_potential}
    \delta_\xi\Theta^\mu[\delta g;g]=\mathcal{L}_\xi\Theta^\mu[\delta g;g]+\Pi^\mu_\xi[\delta g;g],
\end{equation}
where the non-covariant piece $\Pi^\mu_\xi[\delta g;g]:=\Delta_\xi\Theta^\mu[\delta g;g]$ comes solely from replacing $\Gamma^\alpha_{\lambda\beta}$ in Eq.~\eqref{eq:TMG_symplectic_potential} by Eq.~\eqref{eq:TMG_Delta_Gamma}:
\begin{equation}
\label{eq:TMG_Pi}
\begin{aligned}
    \Pi^\mu_\xi[\delta g;g]
    &=\frac{\sqrt{-g}}{32\pi G\mu}\epsilon^{\lambda\mu\nu}\bigl(\partial_\lambda\partial_\beta\xi^\alpha\bigr)\delta\Gamma^\beta_{\nu\alpha}
    =-\frac{\sqrt{-g}}{32\pi G\mu}\epsilon^{\mu\nu\lambda}\delta\Gamma^\alpha_{\lambda\beta}\partial_\nu\partial_\alpha\xi^\beta \\
    &=\frac{\sqrt{-g}}{32\pi G\mu}\epsilon^{\mu\nu\lambda}\partial_\nu\delta\Gamma^\alpha_{\lambda\beta}\partial_\alpha\xi^\beta-\partial_\nu\left(\frac{\sqrt{-g}}{32\pi G\mu}\epsilon^{\mu\nu\lambda}\delta\Gamma^\alpha_{\lambda\beta}\partial_\alpha\xi^\beta\right),
\end{aligned}
\end{equation}
where we used $\epsilon^{\lambda\mu\nu}=\epsilon^{\mu\nu\lambda}$ and the fact that $\partial_\nu(\sqrt{-g}\epsilon^{\mu\nu\lambda})=0$. Antisymmetrizing two variations of $\Theta^\mu$ defines the symplectic current,
\begin{equation}
\label{eq:TMG_symplectic_current}
    \omega^\mu[\delta_1g,\delta_2g;g]=\delta_1\Theta^\mu[\delta_2g;g]-\delta_2\Theta^\mu[\delta_1g;g],
\end{equation}
whose integral over a Cauchy hypersurface $\mathcal B$ gives the presymplectic form on the solution space,
\begin{equation}
\label{eq:TMG_presymplectic_form}
    \Omega_{\mathcal B}[\delta_1g,\delta_2g]=\int_{\mathcal B}\dd\Sigma_\mu\,\omega^\mu[\delta_1g,\delta_2g;g].
\end{equation}

\subsection{TMG Surface Charges and the \texorpdfstring{$Y$}{Y}-Freedom/Ambiguity}
\label{subsec:TMG_surface_charges}

Since the gravitational Chern--Simons Lagrangian is invariant under diffeomorphisms only up to a non-covariant total derivative, the standard Noether--Wald construction \cite{Wald:1993nt,Iyer:1994ys} must be supplemented by the corresponding anomalous terms \cite{Tachikawa:2006sz,Bonora:2011gz,Kim:2013cor,Adami:2021sko}. Specifically, applying $\Delta_\xi=\delta_\xi-\mathcal{L}_\xi$ to Eq.~\eqref{eq:TMG_action} via Eqs.~\eqref{eq:TMG_CS} and~\eqref{eq:TMG_Delta_Gamma} yields the quasi-invariance identity
\begin{equation}
\label{eq:TMG_L_quasi_inv}
    \delta_\xi\mathcal{L}[g]=\partial_\mu\left(\xi^\mu\mathcal{L}[g]+\Xi^\mu_\xi[g]\right),
\end{equation}
where we used $\mathcal{L}_\xi\mathcal{L}[g]=\partial_\mu(\xi^\mu\mathcal{L}[g])$ for a formal scalar density of weight $+1$. An explicit representative for the Lagrangian anomaly current $\Xi^\mu_\xi[g]$ is
\begin{equation}
\label{eq:TMG_Xi_explicit}
    \Xi^\mu_\xi[g]=\frac{\sqrt{-g}}{32\pi G\mu}\epsilon^{\mu\nu\lambda}\partial_\nu\Gamma^\alpha_{\lambda\beta}\,\partial_\alpha\xi^\beta.
\end{equation}

Let $\xi^\mu$ generate an infinitesimal diffeomorphism with $\delta_\xi g_{\mu\nu}=\mathcal{L}_\xi g_{\mu\nu}$. Combining Eq.~\eqref{eq:TMG_variation} (evaluated at $\delta=\delta_\xi$) with Eq.~\eqref{eq:TMG_L_quasi_inv}, the Noether current is
\begin{equation}
\label{eq:TMG_Noether_current}
    J^\mu_\xi[g]:=\Theta^\mu[\delta_\xi g;g]-\xi^\mu\mathcal{L}[g]-\Xi^\mu_\xi[g],
\end{equation}
which on shell (denoted $\approx$, where $E^{\mu\nu}=0$) satisfies $\partial_\mu J^\mu_\xi[g] \approx 0$. Hence $J^\mu_\xi$ is conserved and locally expressible as the divergence of an antisymmetric Noether potential:
\begin{equation}
\label{eq:TMG_Noether_current_conservation}
    J^\mu_\xi[g]\approx\partial_\nu K^{\mu\nu}_\xi[g].
\end{equation}
With the choice \eqref{eq:TMG_Xi_explicit} and in the conventions of \cite{Adami:2021sko},
\begin{equation}
\label{eq:TMG_Noether_potential}
    K^{\mu\nu}_\xi[g]=-\frac{\sqrt{-g}}{8\pi G}\left[\nabla^{[\mu}\xi^{\nu]}+\frac{1}{\mu}\epsilon^{\mu\nu\lambda}\left(S_{\lambda\alpha}\xi^\alpha-\frac{1}{4}\Gamma^\alpha_{\lambda\beta}\nabla_\alpha\xi^\beta\right)\right],
\end{equation}
where
\begin{equation}
\label{eq:TMG_Schouten}
    S_{\mu\nu}:=R_{\mu\nu}-\frac{1}{4}g_{\mu\nu}R
\end{equation}
is the three-dimensional Schouten tensor.

The Lee--Wald symplectic current \cite{Lee:1990nz,Iyer:1994ys} associated with a generic on-shell variation $\delta g$ (solving $\delta E^{\mu\nu}=0$) and a (possibly field-dependent) diffeomorphism $\delta_\xi g$ is
\begin{equation}
\label{eq:TMG_LW_current}
    \omega^\mu_{\mathrm{LW}}[\delta g,\delta_\xi g;g]:=\delta\Theta^\mu[\delta_\xi g;g]-\delta_\xi\Theta^\mu[\delta g;g]-\Theta^\mu[\delta_{\delta\xi} g;g].
\end{equation}
Here $\delta$ acts on all field dependence, including any field dependence in $\xi^\mu$, so subtracting $\Theta^\mu[\delta_{\delta\xi}g;g]$ isolates the variation of $\Theta^\mu$ holding $\xi$ fixed; meanwhile, $\delta_\xi$ evaluates the infinitesimal diffeomorphism along $\xi$ on the metric and its perturbation via $\delta_\xi g=\mathcal{L}_\xi g$ and $\delta_\xi(\delta g)=\mathcal{L}_\xi\delta g$, so that $\omega^\mu_{\mathrm{LW}}[\delta g,\delta_\xi g;g]=\omega^\mu[\delta g,\delta_\xi g;g]$ as a bilinear form in the variations $(\delta g,\delta_\xi g)$. On shell, using $E^{\mu\nu}=0$, $\delta E^{\mu\nu}=0$, Eq.~\eqref{eq:TMG_variation}, and the vector-density identity
\[
\mathcal{L}_\xi\Theta^\mu = \partial_\nu\bigl(2\xi^{[\nu}\Theta^{\mu]}\bigr)+\xi^\mu\partial_\nu\Theta^\nu,
\]
this current reduces to a total derivative,
\begin{equation}
\label{eq:TMG_LW_current_exact}
    \omega^\mu_{\mathrm{LW}}\approx\partial_\nu\Big(\delta K^{\mu\nu}_\xi-K^{\mu\nu}_{\delta\xi}+2\xi^{[\mu}\Theta^{\nu]}[\delta g;g]+\Sigma^{\mu\nu}_\xi[\delta g;g]\Big),
\end{equation}
where $\Sigma^{\mu\nu}_\xi$ is determined by the non-covariance identity
\begin{equation}
\label{eq:TMG_Xi_Pi_identity}
    \delta\Xi^\mu_\xi[g]-\Xi^\mu_{\delta\xi}[g]-\Pi^\mu_\xi[\delta g;g]=\partial_\nu\Sigma^{\mu\nu}_\xi[\delta g;g].
\end{equation}
Substituting Eqs.~\eqref{eq:TMG_Pi} and~\eqref{eq:TMG_Xi_explicit} into Eq.~\eqref{eq:TMG_Xi_Pi_identity}, the $\partial_\nu\delta\Gamma^\alpha_{\lambda\beta}\,\partial_\alpha\xi^\beta$ terms cancel identically, and $\Sigma^{\mu\nu}_\xi$ evaluates explicitly to
\begin{equation}
\label{eq:TMG_Sigma}
    \Sigma^{\mu\nu}_\xi[\delta g;g]=\frac{\sqrt{-g}}{32\pi G\mu}\epsilon^{\mu\nu\lambda}\delta\Gamma^\alpha_{\lambda\beta}\partial_\alpha\xi^\beta.
\end{equation}
Although the individual Chern--Simons pieces in $\delta K^{\mu\nu}_\xi$, $2\xi^{[\mu}\Theta^{\nu]}$, and $\Sigma^{\mu\nu}_\xi$ are not separately covariant---containing bare Christoffel symbols and ordinary derivatives of $\xi^\mu$---all non-covariant terms cancel identically when combined in Eq.~\eqref{eq:TMG_LW_current_exact}, restoring $\nabla_\alpha\xi^\beta$ in the charge potential~\eqref{eq:TMG_charge_CS} below (and remaining independent of any conserved curl added to $\Xi^\mu_\xi$). The explicit step-by-step verification is given in Appendix~\ref{app:CS_covariance}.

The Lee--Wald surface-charge variation is defined as $\slashed{\delta}Q_{\mathrm{LW}}(\xi):=\int_{\mathcal{B}}\omega^\mu_{\mathrm{LW}}[\delta g,\delta_\xi g;g]\,\dd\Sigma_\mu$, which by Eq.~\eqref{eq:TMG_LW_current_exact} reduces to a codimension-two integral over $\partial\mathcal{B}$ and splits into Einstein--Hilbert and Chern--Simons parts:
\begin{equation}
\label{eq:TMG_LW_charge}
    \slashed{\delta}Q_{\mathrm{LW}}(\xi)=\int_{\partial\mathcal{B}}\left(Q^{\mu\nu}_{\mathrm{GR}}+\frac{1}{\mu}Q^{\mu\nu}_{\mathrm{CS}}\right)\dd x_{\mu\nu}.
\end{equation}
In terms of $h_{\mu\nu}$ and $h$, the two contributions are
\begin{equation}
\label{eq:TMG_charge_GR}
    Q^{\mu\nu}_{\mathrm{GR}}=\frac{\sqrt{-g}}{8\pi G}\Big[h^{\lambda[\mu}\nabla_\lambda\xi^{\nu]}-\xi^\lambda\nabla^{[\mu}h^{\nu]}{}_\lambda-\frac{1}{2}h\nabla^{[\mu}\xi^{\nu]}+\xi^{[\mu}\nabla_\lambda h^{\nu]\lambda}-\xi^{[\mu}\nabla^{\nu]}h\Big],
\end{equation}
and
\begin{equation}
\label{eq:TMG_charge_CS}
    Q^{\mu\nu}_{\mathrm{CS}}=\frac{\sqrt{-g}}{8\pi G}\epsilon^{\mu\nu\lambda}\Big[\frac{1}{2}\delta\Gamma^\alpha_{\lambda\beta}\nabla_\alpha\xi^\beta-\delta S_{\lambda\alpha}\xi^\alpha-\xi^\beta S_{\alpha[\beta}h_{\lambda]}{}^\alpha\Big].
\end{equation}

As usual in the covariant phase-space formalism, the symplectic potential is only defined up to a boundary (corner) freedom/ambiguity,
\begin{equation}
\label{eq:TMG_Y_shift}
    \Theta^\mu[\delta g;g]\longrightarrow\Theta^\mu_Y[\delta g;g]=\Theta^\mu[\delta g;g]+\partial_\nu Y^{\mu\nu}[\delta g;g],
    \qquad
    Y^{\mu\nu}=-Y^{\nu\mu},
\end{equation}
where $Y^{\mu\nu}[\delta g;g]$ is a one-form on the solution space (linear in $\delta g$). Notice first what this freedom/ambiguity leaves untouched and what it changes: because $\partial_\mu\partial_\nu Y^{\mu\nu}\equiv 0$, the bulk action variation~\eqref{eq:TMG_variation} and equations of motion $E^{\mu\nu}=0$ are completely unaffected. On the other hand, the symplectic current~\eqref{eq:TMG_symplectic_current} shifts by a total divergence,
\begin{equation}
\label{eq:TMG_omega_Y_shift}
    \omega^\mu_Y[\delta_1 g,\delta_2 g;g]=\omega^\mu[\delta_1 g,\delta_2 g;g]+\partial_\nu\Bigl(\delta_1 Y^{\mu\nu}[\delta_2 g;g]-\delta_2 Y^{\mu\nu}[\delta_1 g;g]\Bigr),
\end{equation}
so the presymplectic form~\eqref{eq:TMG_presymplectic_form} receives an explicit codimension-two corner contribution on $\partial\mathcal{B}$. Because $\delta$, $\delta_\xi$, and $\partial_\nu$ all commute at fixed coordinates, Eq.~\eqref{eq:TMG_Y_shift} shifts the Lee--Wald symplectic current by $\partial_\nu Y^{\mu\nu}[\delta g,\delta_\xi g;g]$ and hence shifts the surface-charge variation according to
\begin{equation}
\label{eq:TMG_Y_charge}
    \slashed{\delta}Q(\xi)=\slashed{\delta}Q_{\mathrm{LW}}(\xi)+\int_{\partial\mathcal{B}}Y^{\mu\nu}[\delta g,\delta_\xi g;g]\,\dd x_{\mu\nu},
\end{equation}
with
\begin{equation}
\label{eq:TMG_Y_bilinear}
    Y^{\mu\nu}[\delta g,\delta_\xi g;g]:=\delta Y^{\mu\nu}[\delta_\xi g;g]-\delta_\xi Y^{\mu\nu}[\delta g;g]-Y^{\mu\nu}[\delta_{\delta\xi} g;g].
\end{equation}

Remarkably, Eqs.~\eqref{eq:TMG_Y_charge}--\eqref{eq:TMG_Y_bilinear} hold even when $Y^{\mu\nu}[\delta g;g]$ is itself \emph{non-covariant} under diffeomorphisms, or depends on gauge-adapted structures such as the null frame used in Eqs.~\eqref{eq:TMG_VCT_B_lambda} and~\eqref{eq:TMG_NVCT_B_lambda} below. From the definition~\eqref{eq:TMG_LW_current} of the Lee--Wald current, this follows directly because $\partial_\nu$ commutes with both $\delta$ and $\delta_\xi$. It is instructive to see that the Noether--Wald representation~\eqref{eq:TMG_LW_current_exact} leads to the exact same result without any residual anomaly. Denoting the diffeomorphism anomaly of the weight $+1$ bivector density $Y^{\mu\nu}$ by $\Delta_\xi Y^{\mu\nu}:=(\delta_\xi-\mathcal{L}_\xi)Y^{\mu\nu}$, the shift~\eqref{eq:TMG_Y_shift} induces
\[
K^{\mu\nu}_\xi \longrightarrow K^{\mu\nu}_\xi + Y^{\mu\nu}[\delta_\xi g;g],
\qquad
\Pi^\mu_\xi \longrightarrow \Pi^\mu_\xi + \partial_\nu\bigl(\Delta_\xi Y^{\mu\nu}[\delta g;g]\bigr),
\qquad
\Sigma^{\mu\nu}_\xi \longrightarrow \Sigma^{\mu\nu}_\xi - \Delta_\xi Y^{\mu\nu}[\delta g;g].
\]
Substituting these shifts into Eq.~\eqref{eq:TMG_LW_current_exact} modifies the bivector inside the divergence by
\[
Y^{\mu\nu}[\delta g,\delta_\xi g;g]
+ 2\xi^{[\mu}\partial_\rho Y^{\nu]\rho}[\delta g;g]
+ \mathcal{L}_\xi Y^{\mu\nu}[\delta g;g].
\]
By the bivector-density identity
\[
2\xi^{[\mu}\partial_\rho Y^{\nu]\rho} + \mathcal{L}_\xi Y^{\mu\nu} = \partial_\rho\bigl(3\xi^{[\rho}Y^{\mu\nu]}\bigr),
\]
the last two terms form the divergence of a totally antisymmetric rank-three density, whose $\partial_\nu$-divergence vanishes identically. Consequently, the Noether--Wald and Lee--Wald prescriptions agree and reproduce the exact charge shift~\eqref{eq:TMG_Y_charge}--\eqref{eq:TMG_Y_bilinear}.

This observation clarifies why the $Y$-freedom/ambiguity plays a decisive role in surface-charge integrability. A field-dependent change of slicing on the solution space merely takes linear combinations of a fixed set of charge-aspect one-forms, leaving their Frobenius involutivity unchanged. By contrast, a $Y$-shift modifies the presymplectic form~\eqref{eq:TMG_presymplectic_form} by a corner integral on $\partial\mathcal{B}$ and therefore alters the charge-aspect one-forms themselves by codimension-two boundary terms. (This differs from adding a spacetime boundary term $\partial_\mu W^\mu$ to the Lagrangian, which shifts $\Theta^\mu$ by $\delta W^\mu$ and drops out identically from both the symplectic current~\eqref{eq:TMG_symplectic_current} and $\slashed{\delta}Q(\xi)$.) As a result, an unadapted $Y^{\mu\nu}$ can introduce artificial, non-closed corner variations that mask the integrability of a non-radiative sector, whereas an adapted choice cancels $\partial_v$ derivatives of the symmetry parameters and extraneous corner variations from $Q^{\mu\nu}_{\mathrm{CS}}$~\cite{Adami:2021sko}. At a null boundary in TMG, fixing $Y^{\mu\nu}$ suitably is thus essential both to isolate the Chern--Simons contribution to the boundary charges and to separate genuine bulk radiation from corner and slicing artifacts.

\subsection{Near-Null-Boundary Geometry and Solution Space}
\label{subsec:TMG_null_geometry}

Following \cite{Adami:2021sko,Adami:2020ugu}, consider a generic null hypersurface $\mathcal{N}$ located at $r=0$ in adapted coordinates $(v,r,\phi)$, with $\phi\sim\phi+2\pi$. The near-boundary metric is taken in the Gaussian null-type gauge
\begin{equation}
\label{eq:TMG_null_metric}
\dd s^2 = -V(v,r,\phi)\dd v^2 +2\eta(v,\phi)\dd v \dd r+R^2(v,r,\phi)\bigl(\dd\phi+U(v,r,\phi)\dd v\bigr)^2,
\end{equation}
where $V|_{r=0}=0$. Expanding the metric functions smoothly in powers of $r$ around $\mathcal{N}$ to the orders relevant for the charge analysis gives
\begin{align}
V(v,r,\phi)&=rV_1(v,\phi)+r^2V_2(v,\phi)+\mathcal{O}(r^3),\label{eq:TMG_V_expansion}\\
U(v,r,\phi)&=U(v,\phi)+rU_1(v,\phi)+\mathcal{O}(r^2),\label{eq:TMG_U_expansion}\\
R^2(v,r,\phi)&=\Omega(v,\phi)^2+rR_1(v,\phi)+\mathcal{O}(r^2).\label{eq:TMG_R_expansion}
\end{align}
Here $\eta$, $\Omega$, and $U$ live on $\mathcal{N}$, while $V_1$, $V_2$, $U_1$, and $R_1$ are radial expansion coefficients. The induced degenerate metric on $\mathcal{N}$ is
\begin{equation}
\label{eq:TMG_induced_metric}
\dd s^2_{\mathcal{N}}=\Omega^2(\dd\phi+U\dd v)^2.
\end{equation}

We introduce two null one-forms (with $l$ denoting the null normal, distinct from the $\mathrm{AdS}_3$ radius in Eq.~\eqref{eq:TMG_action}),
\begin{equation}
\label{eq:TMG_null_normals}
l=-\frac{V}{2}\dd v+\eta\dd r, \qquad n=-\dd v,
\end{equation}
satisfying $l^2=n^2=0$ and $l\cdot n=-1$, together with the transverse spatial metric
\begin{equation}
\label{eq:TMG_projector}
q_{\mu\nu}\dd x^\mu \dd x^\nu=R^2(\dd\phi+U\dd v)^2, \qquad g_{\mu\nu}=q_{\mu\nu}-l_\mu n_\nu-l_\nu n_\mu.
\end{equation}
On $\mathcal{N}$, the null generator is $l^\mu\partial_\mu=\partial_v-U\partial_\phi$. The expansions along $l^\mu$ and $n^\mu$ define the boundary functions $\chi$ and $\tau$,
\begin{align}
\Theta_l&=\frac{\chi}{\Omega}, \qquad\hspace{3mm}\chi:=\partial_v\Omega-\partial_\phi(\Omega U),\label{eq:TMG_chi_def}\\
\Theta_n&=-\frac{\tau}{\Omega},  \qquad\tau:=\frac{R_1}{2\eta\Omega},\label{eq:TMG_tau_def}
\end{align}
while the twist $\omega$, the auxiliary variable $\Upsilon$, the non-affinity parameter $\kappa$ (defined by $l^\nu\nabla_\nu l^\mu=\kappa l^\mu$ on $\mathcal{N}$), and the combination $P$ are given by
\begin{equation}\label{eq:TMG_twist_kappa_P_def}
    \begin{split}
\omega &:= \frac{1}{2}\left(\frac{\Upsilon}{\Omega}+\frac{\partial_\phi\eta}{\eta}\right), \qquad \Upsilon:=-\frac{\Omega^3 U_1}{\eta},\\
\kappa &= \frac{V_1}{2\eta}+\frac{\partial_v\eta}{\eta}-U\frac{\partial_\phi\eta}{\eta}, \qquad P:=\ln\left(\frac{\eta}{\chi^2}\right).
    \end{split}
\end{equation}

Evaluating the null-frame components of $T_{\mu\nu}=R_{\mu\nu}+\frac{2}{l^2}g_{\mu\nu}$ at $r=0$ yields
\begin{align}
T_{ll}&=-\frac{1}{\Omega}\left[\partial_v\chi-\partial_\phi(U\chi)-\kappa\chi\right],\label{eq:TMG_Tll_def}\\
T_{l\phi}&=\partial_v\omega-\partial_\phi(U\omega)+\frac{\chi\omega}{\Omega}-\partial_\phi\kappa,\label{eq:TMG_Tlphi_def}\\
T_{\phi\phi}&=-2\Omega\left[\partial_v\tau-\partial_\phi(U\tau)+\kappa\tau+\frac{\omega^2}{\Omega}+\partial_\phi\left(\frac{\omega}{\Omega}\right)-\frac{\Omega}{l^2}\right].\label{eq:TMG_Tphiphi_def}
\end{align}
At the leading orders relevant to the surface-charge calculation, the metric expansion involves seven functions of $(v,\phi)$: $\eta$, $\Omega$, $U$, $V_1$, $V_2$, $U_1$, and $R_1$. The leading TMG field equations impose three relations among them, leaving four independent boundary functions of $(v,\phi)$. Three of these parametrize the boundary charge aspects, while the fourth---which may be taken to be $T_{ll}$---represents the propagating chiral massive graviton passing through $\mathcal{N}$. Since the TMG equations are third order in derivatives, this near-boundary counting characterizes the data entering the surface charges without implying that the full bulk geometry away from $\mathcal{N}$ is uniquely determined by them.

\subsection{Vanishing-Cotton-Tensor Sector}
\label{subsec:TMG_VCT}

The vanishing-Cotton-tensor (VCT) sector is defined by
\begin{equation}
\label{eq:TMG_VCT_condition}
    C_{\mu\nu}=0.
\end{equation}
On shell, Eq.~\eqref{eq:TMG_EOM} then reduces to the three-dimensional Einstein equations with negative cosmological constant,
\begin{equation}
\label{eq:TMG_VCT_Einstein}
    T_{\mu\nu}=R_{\mu\nu}+\frac{2}{l^2}g_{\mu\nu}=0,
\end{equation}
so no massive-graviton degree of freedom propagates in the bulk; in particular, BTZ black holes \cite{Banados:1992wn,Banados:1992gq} belong to this branch. From Eqs.~\eqref{eq:TMG_Tll_def}--\eqref{eq:TMG_Tphiphi_def}, the condition $T_{\mu\nu}=0$ gives the null-boundary constraints
\begin{align}
\label{eq:TMG_VCT_boundary_eqs}
    &\partial_v\chi-\partial_\phi(U\chi)-\kappa\chi = 0, \\
    &\partial_v\omega-\partial_\phi(U\omega)+\frac{\chi\omega}{\Omega}-\partial_\phi\kappa = 0, \\
    &\partial_v\tau-\partial_\phi(U\tau)+\kappa\tau+\frac{\omega^2}{\Omega}+\partial_\phi\left(\frac{\omega}{\Omega}\right)-\frac{\Omega}{l^2} = 0,
\end{align}
and in particular $T_{ll}=0$, confirming the absence of bulk flux across $\mathcal{N}$.

The residual symmetries preserving the near-boundary gauge \eqref{eq:TMG_null_metric}--\eqref{eq:TMG_R_expansion} are generated by vector fields $\xi^\mu$ of the form \cite{Adami:2021sko}
\begin{align}
\xi^v &= T(v,\phi), \nonumber\\
\xi^r &= r\bigl(\partial_v T-W\bigr)+\frac{r^2}{2\Omega^2}\bigl(\Omega^2 U_1+\partial_\phi\eta\bigr)\partial_\phi T+\mathcal{O}(r^3),\label{eq:null_boundary_symmetry_generator} \\
\xi^\phi &= Y(v,\phi)-\frac{r\eta}{\Omega^2}\partial_\phi T+\frac{r^2\eta R_1}{2\Omega^4}\partial_\phi T+\mathcal{O}(r^3), \nonumber
\end{align}
where $T(v,\phi)$, $W(v,\phi)$, and $Y(v,\phi)$ are arbitrary $2\pi$-periodic functions of $\phi$ (here $Y(v,\phi)$ denotes the angular superrotation parameter, not to be confused with the symplectic-potential bivector $Y^{\mu\nu}$ in Eq.~\eqref{eq:TMG_Y_shift}).

\paragraph{Surface charges with the \texorpdfstring{$Y$}{Y}-freedom/ambiguity.}
Following \cite{Adami:2021sko}, we fix the symplectic potential freedom \eqref{eq:TMG_Y_shift} to be
\begin{equation}
\label{eq:TMG_VCT_Y_ambiguity}
    Y^{\mu\nu}[\delta g;g]=\frac{\sqrt{-g}}{8\pi G\mu}\epsilon^{\mu\nu\lambda}B_\lambda[\delta g;g],
\end{equation}
where in the VCT sector
\begin{equation}
\label{eq:TMG_VCT_B_lambda}
    B_\lambda[\delta g;g]=-\frac{1}{8}\Gamma^\alpha_{\lambda\beta}\delta g^\beta{}_\alpha+\frac{1}{2}n^\alpha l^\beta\delta\Gamma_{\alpha\lambda\beta}-\frac{\delta\Omega}{2\Omega}\partial_\lambda P,
\end{equation}
whose angular component near $r=0$ reads
\begin{equation}
\label{eq:TMG_VCT_B_phi}
    2B_\phi=-\frac{\delta\Omega\,\partial_\phi\Omega}{2\Omega^2}-\frac{\delta\eta\,\partial_\phi\eta}{4\eta^2}+\Omega\tau\,\delta U-\delta\omega-\frac{\delta\Omega}{\Omega}\partial_\phi P+\mathcal{O}(r).
\end{equation}
Notice that Eq.~\eqref{eq:TMG_VCT_B_lambda} explicitly depends on $\Gamma^\alpha_{\lambda\beta}$ as well as on the null-adapted quantities $l^\beta,n^\alpha,\Omega,P$, and is therefore non-covariant; as shown in Subsection~\ref{subsec:TMG_surface_charges}, Eq.~\eqref{eq:TMG_Y_charge} nevertheless holds unambiguously and uses the $-\frac{1}{8}\Gamma^\alpha_{\lambda\beta}\delta g^\beta{}_\alpha$ and $\delta\Omega\,\partial_\lambda P$ terms to cancel normal-derivative parameter terms and extraneous corner variations from $Q^{\mu\nu}_{\mathrm{CS}}$. Adding the corresponding $Y$-term \eqref{eq:TMG_Y_charge} and organizing the integrand in terms of the original symmetry parameters $Y$, $T$, and $W$, the VCT charge variation takes the form \cite{Adami:2021sko}
\begin{align}
\label{eq:TMG_VCT_charge_YTW_form}
\slashed{\delta}Q_{\mathrm{VCT}}(\xi)
\approx
\frac{1}{16\pi G}\int_0^{2\pi}\dd\phi\,\Bigg\{&
Y\left[\delta\tilde{\Upsilon}-\partial_\phi P\,\delta\tilde{\Omega}-\left(\Omega+\frac{1}{2\mu}\frac{\hat{\Upsilon}}{\Omega}\right)\partial_\phi\delta P-2\partial_\phi\delta\tilde{\Omega}\right]
\nonumber\\
&+T\Bigg[U\left(\delta\tilde{\Upsilon}-\partial_\phi P\,\delta\tilde{\Omega}\right)+\frac{\chi}{\Omega}\left(\Omega-\frac{1}{2\mu}\frac{\hat{\Upsilon}}{\Omega}\right)\delta P-U\left(\Omega+\frac{1}{2\mu}\frac{\hat{\Upsilon}}{\Omega}\right)\partial_\phi\delta P
\nonumber\\
&\qquad+\left(2\kappa+\frac{U\partial_\phi\eta}{\eta}-\frac{\partial_v\eta}{\eta}\right)\delta\tilde{\Omega}-2U\partial_\phi\delta\tilde{\Omega}\Bigg]+W\,\delta\tilde{\Omega}\Bigg\},
\end{align}
where
\begin{equation}
\begin{split}
\label{hat-Omega-tilde-Upsilon-def}
    &\hat{\Omega} := \Omega +\frac{1}{\mu}\frac{\Upsilon}{2\Omega}, \qquad
    \tilde{\Omega} := \hat{\Omega} +\frac{1}{\mu}\frac{\partial_\phi\Omega}{\Omega}, \qquad
    \hat{\Upsilon} := \Upsilon + 2\partial_\phi\Omega + \Omega\partial_\phi P, \\
    &\tilde{\Upsilon} := \Upsilon + 2\partial_\phi\hat{\Omega} + \hat{\Omega}\partial_\phi P +\frac{1}{\mu}\biggl\{-2\tau\chi + \frac{\Omega^2}{l^2} + \left(\frac{\Upsilon}{2\Omega}\right)^2 + \frac{1}{4}(\partial_\phi P)^2 + \partial_\phi^{2} P\biggr\}.
\end{split}
\end{equation}

\subsection{Non-Vanishing-Cotton-Tensor Sector}
\label{subsec:TMG_NVCT}

The non-vanishing-Cotton-tensor (NVCT) sector covers generic on-shell solutions of TMG with $C_{\mu\nu}\neq 0$, which accommodate the propagating massive chiral graviton and non-vanishing flux through the null boundary \cite{Adami:2021sko}.

\paragraph{Equations of motion and boundary degrees of freedom.}
In the same near-null-boundary ansatz \eqref{eq:TMG_null_metric}, the TMG equations of motion $E_{\mu\nu}=0$ yield at leading order in $r$:
\begin{align}
&E=E_\mu{}^\mu=-\frac{2V_2}{\eta^2}+\frac{3\Upsilon^2}{2\Omega^4}+\frac{2}{l^2}-\frac{\Upsilon\,\partial_\phi\eta}{\Omega^3\eta}-\frac{(\partial_\phi\eta)^2}{2\eta^2\Omega^2}+\frac{2T_{\phi\phi}}{\Omega^2}=0,\nonumber\\
\label{eq:TMG_NVCT_E_ll}
&E_{ll}=l^\mu l^\nu E_{\mu\nu}=T_{ll}-\frac{1}{\mu\Omega}\Bigg[\omega T_{ll}-\partial_\phi T_{ll}+\partial_v T_{l\phi}-\partial_\phi(UT_{l\phi})-\kappa T_{l\phi}+\frac{\chi T_{l\phi}}{\Omega}\Bigg]=0,\\
&E_{l\phi}=q_\phi{}^\mu l^\nu E_{\mu\nu}=T_{l\phi}-\frac{1}{\mu\Omega}\Bigg[\partial_v T_{\phi\phi}-U\partial_\phi T_{\phi\phi}-2T_{\phi\phi}\partial_\phi U-\frac{\chi T_{\phi\phi}}{2\Omega}-\Omega\partial_\phi\left(\frac{T_{l\phi}}{\Omega}\right)-\omega T_{l\phi}-\tau\Omega T_{ll}-\frac{\chi}{2}\Omega E\Bigg]=0.\nonumber
\end{align}
Here $E$ is the trace and $E_{ll}$, $E_{l\phi}$ are the null-frame components of the TMG equations. Whereas in the VCT sector the four leading Einstein constraints $T_{ll}=T_{l\phi}=T_{\phi\phi}=T_{ln}=0$ govern the radial coefficients $(V_1,U_1,R_1,V_2)$ and leave three independent boundary functions, in the third-order NVCT equations the components $E_{\phi\phi}=0$ and $E_{ln}=0$ bring in higher radial coefficients $(V_3,U_2,R_2)$ and therefore impose no additional leading-order constraints among $(\eta,\Omega,U,V_1,V_2,U_1,R_1)$. Instead, $E=0$ determines $V_2$ algebraically while $E_{ll}=0$ and $E_{l\phi}=0$ provide only two relations among the remaining six functions. The NVCT solution space at these orders is thus parametrized by four independent functions of $(v,\phi)$: three boundary functions analogous to the VCT data, plus $T_{ll}$ encoding the propagating chiral massive graviton.

\paragraph{Surface charges with the \texorpdfstring{$Y$}{Y}-freedom/ambiguity.}
The symmetry generator $\xi^\mu$ retains the form \eqref{eq:null_boundary_symmetry_generator}. We again use the $Y$-freedom/ambiguity \eqref{eq:TMG_VCT_Y_ambiguity}, now with the NVCT boundary one-form \cite{Adami:2021sko}
\begin{equation}
\label{eq:TMG_NVCT_B_lambda}
B_\lambda[\delta g;g]=-\frac{1}{8}\Gamma^\alpha_{\lambda\beta}\delta g^\beta{}_\alpha+\frac{1}{2}n^\alpha l^\beta\delta\Gamma_{\alpha\lambda\beta}+\delta\Omega\left(\frac{l^\alpha T_{\alpha\lambda}}{\chi}-\frac{1}{2\Omega}\partial_\lambda P\right),
\end{equation}
whose angular component at $r=0$ is
\begin{equation}
\label{eq:TMG_NVCT_B_phi}
2B_\phi=-\frac{\delta\Omega\,\partial_\phi\Omega}{2\Omega^2}-\frac{\delta\eta\,\partial_\phi\eta}{4\eta^2}+\Omega\tau\,\delta U-\delta\omega+2\delta\Omega\frac{T_{l\phi}}{\chi}-\frac{\delta\Omega}{\Omega}\partial_\phi P+\mathcal{O}(r).
\end{equation}
Including this $Y$-shift, the NVCT surface-charge variation organized in terms of $Y$, $T$, and $W$ reads
\begin{align}
\label{eq:TMG_NVCT_charge_YTW_form}
\slashed{\delta}Q_{\mathrm{NVCT}}(\xi)
\approx
\frac{1}{16\pi G}\int_0^{2\pi}\dd\phi\,\Bigg\{&
Y\left[\delta\tilde{\Upsilon}_{\mathrm{NVCT}}-\partial_\phi P\,\delta\tilde{\Omega}-\left(\Omega+\frac{1}{2\mu}\frac{\hat{\Upsilon}}{\Omega}\right)\partial_\phi\delta P-2\partial_\phi\delta\tilde{\Omega}\right]
\nonumber\\
&+T\Bigg[U\left(\delta\tilde{\Upsilon}_{\mathrm{NVCT}}-\partial_\phi P\,\delta\tilde{\Omega}\right)+\gamma_{\mathrm{NVCT}}\,\delta P-U\left(\Omega+\frac{1}{2\mu}\frac{\hat{\Upsilon}}{\Omega}\right)\partial_\phi\delta P
\nonumber\\
&\qquad+\left(2\kappa+\frac{U\partial_\phi\eta}{\eta}-\frac{\partial_v\eta}{\eta}\right)\delta\tilde{\Omega}-2U\partial_\phi\delta\tilde{\Omega}-N\,\delta\Omega\Bigg]+W\,\delta\tilde{\Omega}\Bigg\},
\end{align}
where $\hat{\Omega}$, $\tilde{\Omega}$, $\hat{\Upsilon}$, and $\tilde{\Upsilon}$ are defined in Eq.~\eqref{hat-Omega-tilde-Upsilon-def}, and
\begin{align}
    \tilde{\Upsilon}_{\mathrm{NVCT}}&:=\tilde{\Upsilon}-\frac{2}{\mu}\left(T_{\phi\phi}+\Omega\,\partial_\phi\frac{T_{l\phi}}{\chi}\right), \qquad\qquad \gamma_{\mathrm{NVCT}}:=\chi\left(1-\frac{\hat{\Upsilon}}{2\mu\Omega^2}\right)+\frac{T_{l\phi}}{\mu}, \nonumber\\
    N&:=\frac{2T_{ll}\Omega}{\chi}\left(1-\frac{\hat{\Upsilon}}{2\mu\Omega^2}+\frac{T_{l\phi}}{\mu\chi}\right)=\frac{2T_{ll}\Omega}{\chi^2}\gamma_{\mathrm{NVCT}}.\label{eq:TMG_NVCT_defs}
\end{align}
Here $N$ is the chiral massive news function proportional to $T_{ll}$. In the VCT limit $T_{ll}=T_{l\phi}=T_{\phi\phi}=0$, we have $\tilde{\Upsilon}_{\mathrm{NVCT}}\to\tilde{\Upsilon}$, $N\to 0$, and $\gamma_{\mathrm{NVCT}}\to\chi[1-\hat{\Upsilon}/(2\mu\Omega^2)]$, so Eq.~\eqref{eq:TMG_NVCT_charge_YTW_form} reduces smoothly to Eq.~\eqref{eq:TMG_VCT_charge_YTW_form}.
\paragraph{Symmetry transformation and homogeneity of the chiral massive news.}
Under the residual null-boundary symmetries~\eqref{eq:null_boundary_symmetry_generator}, soft boundary data generally acquire inhomogeneous shifts involving derivatives of the symmetry parameters $(T,Y,W)$ (see \cite{Adami:2021nnf} in Einstein gravity and \cite{Taghiloo:2022hxc} in TMG). As shown in \cite{Taghiloo:2022hxc}, however, all such inhomogeneous terms cancel identically in the chiral massive news~\eqref{eq:TMG_NVCT_defs}, which transforms simply as
\begin{equation}
\label{eq:TMG_NVCT_delta_N}
\delta_\xi N=T\,\partial_v N+Y\,\partial_\phi N+(\partial_v T-U\,\partial_\phi T)\,N=D_v(TN)+\widehat{Y}\,\partial_\phi N,
\end{equation}
where $D_v := \partial_v - U\partial_\phi$, $\widehat{Y} := Y + UT$ (matching the shifted superrotation parameter in \cite{Taghiloo:2022hxc}), and in particular $\delta_W N = 0$.

Equation~\eqref{eq:TMG_NVCT_delta_N} confirms that $\delta_\xi N$ is strictly \emph{homogeneous} in $N$ (free of inhomogeneous shifts in derivatives of $T$, $Y$, or $W$), in full agreement with the general bulk-mode criterion formulated in \cite{Adami:2021nnf} and applied to TMG in \cite{Taghiloo:2022hxc}. As emphasized in \cite{Adami:2021nnf,Taghiloo:2022hxc}, a defining condition for a boundary function to represent a genuine propagating bulk mode (a hard radiative degree of freedom) is precisely that its transformation under residual boundary diffeomorphisms be homogeneous, so that vanishing of the mode is an invariant property along every symmetry orbit: $\delta_\xi N|_{N=0}=0$. Specifically, $N$ transforms with weight zero under both superrotations $Y$ and radial rescalings $W$, and as a one-form density of weight $+1$ under $v$-supertranslations $T$. Because $\delta_\xi N|_{N=0}=0$, boundary symmetries cannot create or annihilate chiral massive gravitons out of the non-radiative VCT sector, distinguishing $N$ as a genuine hard radiative mode rather than a slicing-dependent soft degree of freedom.

%%%%%%%%%%%%%%%%%%%%%%%%%%%%%%%%%%%%%%%%%%%%%%%%%%%%%%%%%%%%%%%%%%%%%%%%%%%%%%%%%%%%

\section{Geometric Aspects of Covariant Phase Space and Charge Integrability}
\label{sec:SPS_geometry}

In Section~\ref{sec:TMG}, we reviewed the near-null-boundary surface-charge variations of TMG in the VCT and NVCT sectors, culminating in Eqs.~\eqref{eq:TMG_VCT_charge_YTW_form} and~\eqref{eq:TMG_NVCT_charge_YTW_form}. In the covariant phase-space formalism, the variation of a surface charge associated with an admissible symmetry generator defines a one-form on the solution phase space (SPS). Whether this one-form can be integrated to define a conserved or quasi-local charge depends on its integrability properties. The standard Wald--Zoupas criterion \cite{Wald:1999wa} tests the closure of the charge variation in a chosen representation; however, failure of this criterion does not by itself imply the presence of a physical flux, as the apparent obstruction may simply reflect the choice of slicing on the SPS.

Following \cite{Golshani:2026lvc} (see also \cite{Gomes:2016mwl,Riello:2019tad,Adami:2024gdx,Golshani:2024fry}), we review the geometric framework needed to distinguish slicing-dependent non-integrability from an intrinsic obstruction. We introduce the charge-aspect one-forms, the SPS connection and torsion, the Frobenius integrability criterion, and frame transformations on the SPS. These tools will be applied directly in Section~\ref{sec:TMG_Frobenius} to analyze the surface-charge variations in the VCT and NVCT sectors of TMG.

\subsection{Charge Aspects and the Solution Phase Space}
\label{subsec:SPS_charge_aspects}

Let $\mathcal{P}$ denote the solution phase space, whose points correspond to admissible solutions satisfying the boundary conditions under consideration. We denote the exterior derivative on $\mathcal{P}$ by $\delta$ (with $\delta^2=0$) and the field-space wedge product by $\curlywedge$, both acting on solution-space differential forms and kept distinct from the spacetime exterior derivative $\dd$ and spacetime wedge product $\wedge$.

For a symmetry generator $\xi$, the surface-charge variation evaluated on a codimension-two boundary cross-section $\partial\mathcal{B}$ is a one-form on $\mathcal{P}$. Following \cite{Golshani:2026lvc}, we expand it in a local basis of charge-aspect one-forms $\beta_a$ on $\mathcal{P}$ as
\begin{equation}
\label{eq:SPS_charge_variation}
    \slashed{\delta}Q(\xi)=\int_{\partial\mathcal{B}}\mu^a(\xi)\,\beta_a,
\end{equation}
where repeated indices $a=1,\ldots,n$ are summed over the charge sector, and $\mu^a(\xi)$ denote the components of the symmetry generator in the chosen charge basis. For the three-dimensional null-boundary analysis of Section~\ref{sec:TMG}, $\partial\mathcal{B}\simeq S^1$ is parametrized by the periodic coordinate $\phi\in[0,2\pi]$, and Eq.~\eqref{eq:SPS_charge_variation} reduces directly to the angular integral $\int_0^{2\pi}\dd\phi\,\mu^a(\xi)\,\beta_a$. Throughout, we keep track of any field-space dependence of the symmetry parameters $\mu^a(\xi)$ when relating different slicings.

At each boundary point, the one-forms $\beta_a$ define a local coframe for the charge sector of $\mathcal{P}$. Their explicit form depends on the choice of charge variables and on the slicing used to parametrize $\mathcal{P}$, so a non-vanishing $\delta\beta_a$ does not necessarily indicate an intrinsic obstruction to integrability. To separate frame-dependent mixing from an intrinsic obstruction, we introduce the SPS Cartan structure equation \cite{Golshani:2026lvc},
\begin{equation}
\label{eq:SPS_Cartan_structure}
    \delta\beta_a=A_a{}^b\curlywedge\beta_b+F_a,
\end{equation}
where $A_a{}^b$ is the connection one-form on the charge bundle and $F_a$ is the corresponding torsion two-form. This decomposition separates the connection contribution, which encodes the mixing of charge aspects under changes of frame, from the torsion contribution, which transforms tensorially under invertible frame transformations.

\subsection{Frobenius Integrability Criterion}
\label{subsec:SPS_Frobenius}

In a given representation with field-independent symmetry parameters ($\delta\mu^a(\xi)=0$), the strict Wald--Zoupas integrability condition \cite{Wald:1999wa} (see also \cite{Compere:2015knw} for field-dependent generalizations) requires the charge variation to be closed on $\mathcal{P}$,
\begin{equation}
\label{eq:SPS_WZ_condition}
    \delta\bigl(\slashed{\delta}Q(\xi)\bigr)=0 \qquad (\delta\mu^a(\xi)=0),
\end{equation}
which locally corresponds to $\delta\beta_a = 0$ for all $a=1,\ldots,n$. However, Eq.~\eqref{eq:SPS_WZ_condition} is not invariant under field-dependent redefinitions of the symmetry parameters: even when a charge distribution admits integrable coordinates on $\mathcal{P}$, a non-adapted choice of frame can violate $\delta\beta_a = 0$.

The geometric framework of \cite{Golshani:2026lvc} replaces this frame-dependent test with a criterion for the integrability of the distribution spanned by $\{\beta_a\}$ (evaluated pointwise at fixed $\phi$ on the local jet space of boundary data). Suppose the charge sector has rank $n$, and define the associated $n$-form
\begin{equation}
\label{eq:SPS_charge_volume_form}
    \mathcal{B}:=\beta_1\curlywedge\beta_2\curlywedge\cdots\curlywedge\beta_n.
\end{equation}
On a patch where the charge aspects are linearly independent, $\mathcal{B}$ is non-vanishing. The dual-Frobenius condition is
\begin{equation}
\label{eq:SPS_Frobenius_criterion}
    \inbox{\delta\beta_a\curlywedge\mathcal{B}=0, \qquad a=1,\ldots,n.}
\end{equation}
Using the Cartan structure equation~\eqref{eq:SPS_Cartan_structure} together with $\beta_b\curlywedge\mathcal{B}=0$, the connection piece drops out automatically, leaving $\delta\beta_a\curlywedge\mathcal{B}=F_a\curlywedge\mathcal{B}$. Under the regularity and constant-rank assumptions of the dual Frobenius theorem \cite{Lee2013}, Eq.~\eqref{eq:SPS_Frobenius_criterion} guarantees that the charge distribution is involutive (so one may take $F_a=0$) and hence that there exists, at least locally on $\mathcal{P}$, a slicing adapted to integrable charge aspects. When $\slashed{\delta}Q(\xi)$ is integrated over $\partial\mathcal{B}\simeq S^1$, passing from the local algebraic integrable coframe guaranteed by Eq.~\eqref{eq:SPS_Frobenius_criterion} to a desired parametrization of the integrated charges may additionally involve integration by parts with respect to $\phi$, as we will encounter in Section~\ref{sec:TMG_Frobenius}.

Because a $Y$-shift~\eqref{eq:TMG_Y_shift} modifies the corner presymplectic form on $\mathcal{P}$, the applicability of this SPS coframe and dual-Frobenius framework restricts $Y^{\mu\nu}$ to an admissible class satisfying two purely phase-space conditions: (i) no $\partial_v$ derivatives of the symmetry parameters $\mu^a(\xi)$ may remain in $\slashed{\delta}Q(\xi)$, so that after angular integration by parts in $\phi$ (if needed) the variation takes the form~\eqref{eq:SPS_charge_variation} with the same parameters $\mu^a$; and (ii) the resulting one-forms $\{\beta_a\}$ must be linearly independent with constant rank $n$ ($\mathcal{B}\neq 0$) on a finite-dimensional boundary jet space. In TMG, raw Lee--Wald ($Y^{\mu\nu}=0$) already fails condition (i) due to $\partial_v \mu^a$ terms in $Q^{\mu\nu}_{\mathrm{CS}}$. For any $Y$ within this admissible class---regardless of spacetime covariance, since $Y$ enters the SPS solely as a field-space one-form---the Cartan decomposition and Frobenius theorem operate in the exact same way to test the integrability of the $Y$-modified corner symplectic structure.

\subsection{SPS Frame Transformations and the Connection}
\label{subsec:SPS_frame_transformations}

A local change of slicing on the solution phase space is represented by an invertible change of frame in the charge bundle. Let $\Lambda_a{}^b$ be an invertible matrix on $\mathcal{P}$, and define a new set of charge aspects by
\begin{equation}
\label{eq:SPS_frame_transformation}
    \beta_a=\Lambda_a{}^b\,\widetilde{\beta}_b.
\end{equation}
The components of the symmetry generator transform contragrediently,
\begin{equation}
\label{eq:SPS_generator_transformation}
    \widetilde{\mu}^{\,b}=\mu^a\Lambda_a{}^b, \qquad \mu^a\beta_a=\widetilde{\mu}^{\,b}\widetilde{\beta}_b,
\end{equation}
leaving the surface-charge variation~\eqref{eq:SPS_charge_variation} invariant.

In an integrable frame, the charge aspects can be written locally as exact one-forms on $\mathcal{P}$,
\begin{equation}
\label{eq:SPS_exact_frame}
    \widetilde{\beta}_a=\delta Q_a,
\end{equation}
where $Q_a$ are local charge-aspect potentials on $\partial\mathcal{B}$, so that $\delta\widetilde{\beta}_a = 0$, and both the connection and torsion vanish:
\begin{equation}
\label{eq:SPS_integrable_frame_AF}
    \widetilde{A}_a{}^b=0, \qquad \widetilde{F}_a=0.
\end{equation}
Applying the transformation~\eqref{eq:SPS_frame_transformation} to an arbitrary frame yields
\[
\delta\beta_a = \bigl(\delta\Lambda\,\Lambda^{-1}\bigr)_a{}^b\curlywedge\beta_b + \Lambda_a{}^b\delta\widetilde{\beta}_b.
\]
Consequently, whenever the distribution admits an integrable frame, the connection takes the pure-gauge form
\begin{equation}
\label{eq:SPS_pure_gauge_connection}
    A_a{}^b=\left(\delta\Lambda\,\Lambda^{-1}\right)_a{}^b=-\left(\Lambda\,\delta\Lambda^{-1}\right)_a{}^b,
\end{equation}
and the associated curvature two-form,
\begin{equation}
\label{eq:SPS_curvature}
    R_a{}^b:=\delta A_a{}^b-A_a{}^c\curlywedge A_c{}^b,
\end{equation}
vanishes identically ($R_a{}^b=0$). A non-vanishing yet flat connection therefore encodes only the mixing of charge aspects induced by a change of slicing, without representing an intrinsic obstruction to integrability.

By contrast, under a general frame transformation~\eqref{eq:SPS_frame_transformation}, the torsion two-form transforms homogeneously:
\begin{equation}
\label{eq:SPS_torsion_transformation}
    F_a=\Lambda_a{}^b\,\widetilde{F}_b.
\end{equation}
The vanishing of torsion is therefore invariant under all invertible frame transformations, whereas a non-vanishing torsion cannot be removed by any change of slicing.

\subsection{Fake Flux and Genuine Flux}
\label{subsec:SPS_fake_genuine_flux}

The Cartan structure equation~\eqref{eq:SPS_Cartan_structure} provides a clean geometric distinction between two sources of apparent non-integrability.

\paragraph{Fake flux.}
The connection contribution to the exterior derivative of a charge aspect is
\begin{equation}
\label{eq:SPS_fake_flux}
    \left.\delta\beta_a\right|_{\mathrm{connection}}=A_a{}^b\curlywedge\beta_b.
\end{equation}
When $F_a=0$ (so that the Frobenius condition~\eqref{eq:SPS_Frobenius_criterion} holds and the connection is flat), this contribution reflects solely the choice of frame on $\mathcal{P}$. It can be eliminated locally by passing to an integrable slicing $\{\widetilde{\beta}_a\}$, as occurs in the VCT sector of TMG when moving from $(Y,T,W)$ to the exact algebraic coframe $\widetilde{\beta}_a$ (and subsequently to $(\widehat{Y},\widehat{W},\widehat{T})$ after integration by parts). In this sense, ``fake flux'' denotes a slicing-dependent non-closure of the charge variation rather than a physical flux.

\paragraph{Genuine flux.}
A non-vanishing torsion,
\begin{equation}
\label{eq:SPS_genuine_flux}
    F_a\neq 0,
\end{equation}
signaled by the violation of the Frobenius criterion~\eqref{eq:SPS_Frobenius_criterion}, constitutes an intrinsic obstruction that cannot be removed by any invertible change of frame. In gravitational theories, such an obstruction reflects propagating bulk degrees of freedom crossing the boundary---in TMG, the chiral massive graviton mode encoded by $T_{ll}$ (or $N$) in the NVCT sector.

Once a slicing is chosen, the surface-charge variation is often split into an integrable part and a non-integrable flux contribution,
\begin{equation}
\label{eq:SPS_surface_flux_split}
    \slashed{\delta}Q(\xi)=\delta Q^{\mathrm{I}}(\xi)+\mathcal{F}(\xi).
\end{equation}
The SPS torsion $F_a$ and the flux $\mathcal{F}(\xi)$ are distinct objects: $F_a$ is a two-form on $\mathcal{P}$ characterizing the non-involutivity of the charge-aspect coframe, whereas $\mathcal{F}(\xi)$ is a one-form on $\mathcal{P}$ (integrated over $\partial\mathcal{B}$) evaluated for a given symmetry generator $\xi$. Their relationship is fixed by the charge-aspect decomposition~\eqref{eq:SPS_charge_variation} and the Cartan structure equation~\eqref{eq:SPS_Cartan_structure}:
\begin{equation}
\label{eq:SPS_flux_summary}
\begin{aligned}
    \text{connection contribution }\bigl(F_a=0\bigr) &\quad\longleftrightarrow\quad \text{slicing-dependent fake flux}, \\
    \text{non-vanishing torsion }\bigl(F_a\neq 0\bigr) &\quad\longleftrightarrow\quad \text{slicing-independent obstruction (genuine flux)}.
\end{aligned}
\end{equation}

%%%%%%%%%%%%%%%%%%%%%%%%%%%%%%%%%%%%%%%%%%%%%%%%%%%%%%%%%%%%%%%%%%%%%%%%%%%%%%%%%%%%

\section{Frobenius Integrability of Surface Charges in TMG}
\label{sec:TMG_Frobenius}

We now apply the geometric SPS framework of Section~\ref{sec:SPS_geometry} to the null-boundary surface-charge variations of TMG derived in Section~\ref{sec:TMG}. Working directly in the original $(Y,T,W)$ symmetry-parameter basis for both the VCT and NVCT sectors, we identify the charge-aspect one-forms $\beta_a$, evaluate their field-space exterior derivatives $\delta\beta_a$, and check the dual-Frobenius conditions $\delta\beta_a\curlywedge\mathcal{B}=0$. We also extract the explicit SPS connection $A_a{}^b$ and torsion two-form $F_a$ in each branch, thereby distinguishing slicing-dependent non-closure in the VCT sector from the genuine chiral massive graviton flux in the NVCT sector.

\subsection{Frobenius Integrability in the VCT Sector}
\label{subsec:TMG_VCT_Frobenius}

We begin with the Frobenius integrability of the VCT surface-charge variation organized in terms of the symmetry parameters $Y$, $T$, and $W$, given in Eq.~\eqref{eq:TMG_VCT_charge_YTW_form}.

Reading directly from Eq.~\eqref{eq:TMG_VCT_charge_YTW_form}, a natural choice of charge-aspect one-forms is
\begin{align}
    \beta_1^{\mathrm{VCT}}&:=\delta\tilde{\Upsilon}-\partial_\phi P\,\delta\tilde{\Omega}-\left(\Omega+\frac{1}{2\mu}\frac{\hat{\Upsilon}}{\Omega}\right)\partial_\phi\delta P-2\partial_\phi\delta\tilde{\Omega},\label{eq:TMG_VCT_beta1}\\
    \beta_2^{\mathrm{VCT}}&:=U\left(\delta\tilde{\Upsilon}-\partial_\phi P\,\delta\tilde{\Omega}\right)+\frac{\chi}{\Omega}\left(\Omega-\frac{1}{2\mu}\frac{\hat{\Upsilon}}{\Omega}\right)\delta P-U\left(\Omega+\frac{1}{2\mu}\frac{\hat{\Upsilon}}{\Omega}\right)\partial_\phi\delta P \nonumber\\
    &\qquad+\left(2\kappa+\frac{U\partial_\phi\eta}{\eta}-\frac{\partial_v\eta}{\eta}\right)\delta\tilde{\Omega}-2U\partial_\phi\delta\tilde{\Omega}
    =U\,\beta_1^{\mathrm{VCT}}+\gamma_{\mathrm{VCT}}\,\delta P-\Gamma\,\delta\tilde{\Omega},\label{eq:TMG_VCT_beta2}\\
    \beta_3^{\mathrm{VCT}}&:=\delta\tilde{\Omega},\label{eq:TMG_VCT_beta3}
\end{align}
where we introduced the shorthand functions
\begin{equation}
\label{eq:TMG_VCT_gamma_sigma_def}
    \gamma_{\mathrm{VCT}}:=\frac{\chi}{\Omega}\left(\Omega-\frac{1}{2\mu}\frac{\hat{\Upsilon}}{\Omega}\right)=\chi\left(1-\frac{\hat{\Upsilon}}{2\mu\Omega^2}\right),
    \qquad
    \Gamma:=-\left(2\kappa+\frac{U\partial_\phi\eta}{\eta}-\frac{\partial_v\eta}{\eta}\right).
\end{equation}
Note that $\Gamma$ follows the null-surface thermodynamics convention of \cite{Taghiloo:2022hxc} and is distinct from the Christoffel symbols $\Gamma^\alpha_{\mu\nu}$ in Section~\ref{sec:TMG}. The corresponding generator coefficients are
\begin{equation}
\label{eq:TMG_VCT_mu_YTW}
    \mu_{\mathrm{VCT}}^1(\xi):=\frac{Y}{16\pi G}, \qquad \mu_{\mathrm{VCT}}^2(\xi):=\frac{T}{16\pi G}, \qquad \mu_{\mathrm{VCT}}^3(\xi):=\frac{W}{16\pi G},
\end{equation}
so that Eq.~\eqref{eq:TMG_VCT_charge_YTW_form} assumes the geometric form~\eqref{eq:SPS_charge_variation}:
\begin{equation}
\label{eq:TMG_VCT_geometric_decomposition}
    \slashed{\delta}Q_{\mathrm{VCT}}(\xi)\approx\int_0^{2\pi}\dd\phi\,\mu_{\mathrm{VCT}}^a(\xi)\,\beta_a^{\mathrm{VCT}},
\end{equation}
with $a$ summed over $a=1,2,3$.

We next evaluate the field-space exterior derivatives of these one-forms. From the definitions~\eqref{hat-Omega-tilde-Upsilon-def} (with $\delta\mu=0$), one obtains the identity
\begin{equation}
\label{eq:TMG_Omega_Upsilon_identity}
    \Omega+\frac{1}{2\mu}\frac{\hat{\Upsilon}}{\Omega}=\tilde{\Omega}+\frac{1}{2\mu}\partial_\phi P
    \qquad\implies\qquad
    \delta\left(\Omega+\frac{1}{2\mu}\frac{\hat{\Upsilon}}{\Omega}\right)=\delta\tilde{\Omega}+\frac{1}{2\mu}\partial_\phi\delta P.
\end{equation}
Using $[\delta,\partial_\phi]=0$, $\delta^2=0$, and Eq.~\eqref{eq:TMG_Omega_Upsilon_identity}, we find
\begin{align}
    \delta\beta_1^{\mathrm{VCT}}&=-\partial_\phi\delta P\curlywedge\delta\tilde{\Omega}-\delta\left(\Omega+\frac{1}{2\mu}\frac{\hat{\Upsilon}}{\Omega}\right)\curlywedge\partial_\phi\delta P=0,\label{eq:TMG_VCT_dbeta1}\\
    \delta\beta_2^{\mathrm{VCT}}&=\delta U\curlywedge\beta_1^{\mathrm{VCT}}+\delta\gamma_{\mathrm{VCT}}\curlywedge\delta P-\delta\Gamma\curlywedge\delta\tilde{\Omega},\label{eq:TMG_VCT_dbeta2}\\
    \delta\beta_3^{\mathrm{VCT}}&=0.\label{eq:TMG_VCT_dbeta3}
\end{align}
For field-independent symmetry parameters ($\delta Y=\delta T=\delta W=0$, i.e.\ $\delta\mu_{\mathrm{VCT}}^a=0$), the strict Wald--Zoupas condition~\eqref{eq:SPS_WZ_condition} therefore holds in the $Y$- and $W$-sectors ($\delta\beta_1^{\mathrm{VCT}}=\delta\beta_3^{\mathrm{VCT}}=0$) and fails in the $T$-sector ($\delta\beta_2^{\mathrm{VCT}}\neq 0$).

The corresponding charge-aspect volume form is
\begin{equation}
\label{eq:TMG_VCT_volume_form}
    \mathcal{B}_{\mathrm{VCT}}:=\beta_1^{\mathrm{VCT}}\curlywedge\beta_2^{\mathrm{VCT}}\curlywedge\beta_3^{\mathrm{VCT}}.
\end{equation}
Substituting Eqs.~\eqref{eq:TMG_VCT_beta1}--\eqref{eq:TMG_VCT_beta3} into Eq.~\eqref{eq:TMG_VCT_volume_form} yields
\begin{align}
\label{eq:TMG_VCT_volume_form_explicit}
\mathcal{B}_{\mathrm{VCT}}&=\chi\left(1-\frac{\hat{\Upsilon}}{2\mu\Omega^2}\right)\Bigg[\delta\tilde{\Upsilon}-\Omega\left(1+\frac{\hat{\Upsilon}}{2\mu\Omega^2}\right)\partial_\phi\delta P-2\,\partial_\phi\delta\tilde{\Omega}\Bigg]\curlywedge\delta P\curlywedge\delta\tilde{\Omega}\nonumber\\
&=\gamma_{\mathrm{VCT}}\,\beta_1^{\mathrm{VCT}}\curlywedge\delta P\curlywedge\delta\tilde{\Omega}.
\end{align}
On the regular patch of $\mathcal{P}$ where $\gamma_{\mathrm{VCT}}\neq 0$ (i.e.\ $\chi\neq 0$ and $1-\hat{\Upsilon}/(2\mu\Omega^2)\neq 0$), $\mathcal{B}_{\mathrm{VCT}}$ is non-vanishing and $\{\beta_1^{\mathrm{VCT}}, \beta_2^{\mathrm{VCT}}, \beta_3^{\mathrm{VCT}}\}$ forms a rank-three coframe. Since $\delta\beta_1^{\mathrm{VCT}}=\delta\beta_3^{\mathrm{VCT}}=0$, the first and third Frobenius conditions hold trivially. For the second condition, every term on the right-hand side of Eq.~\eqref{eq:TMG_VCT_dbeta2} is wedged with $\beta_1^{\mathrm{VCT}}$, $\delta P$, or $\delta\tilde{\Omega}$, each of which already appears in Eq.~\eqref{eq:TMG_VCT_volume_form_explicit}, so $\delta\beta_2^{\mathrm{VCT}}\curlywedge\mathcal{B}_{\mathrm{VCT}}=0$ immediately. The Frobenius conditions are consequently
\begin{align}
    \delta\beta_1^{\mathrm{VCT}}\curlywedge\mathcal{B}_{\mathrm{VCT}}&=0,\label{eq:TMG_VCT_Frobenius1}\\
    \delta\beta_2^{\mathrm{VCT}}\curlywedge\mathcal{B}_{\mathrm{VCT}}&=0,\label{eq:TMG_VCT_Frobenius2}\\
    \delta\beta_3^{\mathrm{VCT}}\curlywedge\mathcal{B}_{\mathrm{VCT}}&=0.\label{eq:TMG_VCT_Frobenius3}
\end{align}

\paragraph{Connection, algebraic frame transformation, and integrable slicing.}
To make the Cartan structure~\eqref{eq:SPS_Cartan_structure} explicit in the VCT sector, we solve Eq.~\eqref{eq:TMG_VCT_beta2} for $\delta P$ on the patch $\gamma_{\mathrm{VCT}}\neq 0$,
\begin{equation}
    \delta P=\frac{1}{\gamma_{\mathrm{VCT}}}\Bigl(\beta_2^{\mathrm{VCT}}-U\,\beta_1^{\mathrm{VCT}}+\Gamma\,\beta_3^{\mathrm{VCT}}\Bigr),
\end{equation}
and substitute into Eq.~\eqref{eq:TMG_VCT_dbeta2}. This casts $\delta\beta_a^{\mathrm{VCT}}$ into the pure-connection form
\begin{equation}
    \delta\beta_a^{\mathrm{VCT}}=(A_{\mathrm{VCT}})_a{}^b\curlywedge\beta_b^{\mathrm{VCT}}, \qquad F_a^{\mathrm{VCT}}=0,
\end{equation}
with $(A_{\mathrm{VCT}})_1{}^b=(A_{\mathrm{VCT}})_3{}^b=0$ and
\begin{equation}
\label{eq:TMG_VCT_connection_VCT}
    (A_{\mathrm{VCT}})_2{}^1=\gamma_{\mathrm{VCT}}\,\delta\!\left(\frac{U}{\gamma_{\mathrm{VCT}}}\right), \qquad (A_{\mathrm{VCT}})_2{}^2=\delta\ln|\gamma_{\mathrm{VCT}}|, \qquad (A_{\mathrm{VCT}})_2{}^3=-\gamma_{\mathrm{VCT}}\,\delta\!\left(\frac{\Gamma}{\gamma_{\mathrm{VCT}}}\right).
\end{equation}
Equivalently, introducing the local coframe $\widetilde{\beta}_b := (\beta_1^{\mathrm{VCT}},\,\delta P,\,\delta\tilde{\Omega})^T$, Eqs.~\eqref{eq:TMG_VCT_beta1}--\eqref{eq:TMG_VCT_beta3} take the invertible matrix form $\beta_a^{\mathrm{VCT}} = (\Lambda_{\mathrm{VCT}})_a{}^b\,\widetilde{\beta}_b$ of Eq.~\eqref{eq:SPS_frame_transformation}, with
\begin{equation}
\label{eq:TMG_VCT_Lambda}
    \Lambda_{\mathrm{VCT}}=\begin{pmatrix} 1 & 0 & 0 \\ U & \gamma_{\mathrm{VCT}} & -\Gamma \\ 0 & 0 & 1 \end{pmatrix}, \qquad \det\Lambda_{\mathrm{VCT}}=\gamma_{\mathrm{VCT}}\neq 0.
\end{equation}
One verifies immediately that $(A_{\mathrm{VCT}})_a{}^b = \bigl(\delta\Lambda_{\mathrm{VCT}}\,\Lambda_{\mathrm{VCT}}^{-1}\bigr)_a{}^b$, matching Eq.~\eqref{eq:SPS_pure_gauge_connection}, so the curvature~\eqref{eq:SPS_curvature} vanishes identically ($R_a{}^b=0$). Using Eq.~\eqref{eq:TMG_Omega_Upsilon_identity}, the transformed one-forms $\widetilde{\beta}_b$ are already locally exact on $\mathcal{P}$ without any integration by parts in $\phi$:
\begin{equation}
\label{eq:TMG_VCT_exact_aspects}
    \widetilde{\beta}_1=\delta\!\left[\tilde{\Upsilon}-\tilde{\Omega}\,\partial_\phi P-\frac{1}{4\mu}(\partial_\phi P)^2-2\partial_\phi\tilde{\Omega}\right], \qquad \widetilde{\beta}_2=\delta P, \qquad \widetilde{\beta}_3=\delta\tilde{\Omega},
\end{equation}
with algebraic symmetry parameters $\widetilde{\mu}^{\,b}=\mu_{\mathrm{VCT}}^a(\Lambda_{\mathrm{VCT}})_a{}^b = (\widetilde{Y},\,\widetilde{T},\,\widetilde{W})/(16\pi G)$, where
\begin{equation}
\label{eq:TMG_VCT_tilde_parameters}
    \widetilde{Y}:=Y+UT, \qquad \widetilde{T}:=\gamma_{\mathrm{VCT}}\,T, \qquad \widetilde{W}:=W-\Gamma T.
\end{equation}
In this algebraic slicing, the surface-charge variation~\eqref{eq:TMG_VCT_geometric_decomposition} takes the pointwise-integrable form
\begin{equation}
\label{eq:TMG_VCT_charge_tilde_parameters}
    \slashed{\delta}Q_{\mathrm{VCT}}(\xi)\approx\int_0^{2\pi}\dd\phi\,\widetilde{\mu}^{\,b}\,\widetilde{\beta}_b=\frac{1}{16\pi G}\int_0^{2\pi}\dd\phi\,\Bigg\{\widetilde{Y}\,\delta\!\left[\tilde{\Upsilon}-\tilde{\Omega}\,\partial_\phi P-\frac{1}{4\mu}(\partial_\phi P)^2-2\partial_\phi\tilde{\Omega}\right]+\widetilde{T}\,\delta P+\widetilde{W}\,\delta\tilde{\Omega}\Bigg\},
\end{equation}
which integrates directly to an exact surface charge upon holding $\delta\widetilde{Y}=\delta\widetilde{T}=\delta\widetilde{W}=0$. Thus, in strict accordance with Section~\ref{sec:SPS_geometry}, the non-closure of $\beta_2^{\mathrm{VCT}}$ is a slicing-dependent fake flux removed locally by $\Lambda_{\mathrm{VCT}}$.

To match the simplified charge basis $(\tilde{\Upsilon},\tilde{\Omega},P)$ of \cite{Adami:2021sko}, we perform an additional $\phi$-integration by parts that shifts the $\partial_\phi$-derivatives in $\widetilde{\beta}_1$ onto the symmetry parameters. To determine this integrable slicing explicitly, we first rewrite Eq.~\eqref{eq:TMG_VCT_charge_YTW_form} by regrouping the terms according to the field variations $\delta\tilde{\Upsilon}$, $\delta\tilde{\Omega}$, and $\delta P$, while isolating the derivative variations $\partial_\phi\delta P$ and $\partial_\phi\delta\tilde{\Omega}$:
\begin{align}
\slashed{\delta}Q_{\mathrm{VCT}}(\xi)
\approx
\frac{1}{16\pi G}\int_0^{2\pi}\dd \phi\,\Bigg\{&(Y+UT)\delta\tilde{\Upsilon}+\left[W-\Gamma T-(Y+UT)\partial_\phi P\right]\delta\tilde{\Omega}+\frac{\chi T}{\Omega}\left(\Omega-\frac{1}{2\mu}\frac{\hat{\Upsilon}}{\Omega}\right)\delta P\nonumber\\
&-\left(Y+UT\right)\left(\Omega+\frac{1}{2\mu}\frac{\hat{\Upsilon}}{\Omega}\right)\partial_\phi\delta P-2(Y+UT)\partial_\phi\delta\tilde{\Omega}\Bigg\}.
\end{align}
We now perform an integration by parts on the last two terms to transfer the $\phi$-derivatives from $\delta P$ and $\delta\tilde{\Omega}$ onto their coefficients. Since the boundary terms produced in this step are full derivatives with respect to $\phi$, they vanish upon integration over the periodic coordinate $\phi\in[0,2\pi]$, yielding
\begin{align}
\slashed{\delta}Q_{\mathrm{VCT}}(\xi)
\approx
\frac{1}{16\pi G}\int_0^{2\pi}\dd \phi\,\Bigg\{&(Y+UT)\delta\tilde{\Upsilon}+\left[W-\Gamma T-(Y+UT)\partial_\phi P+2\partial_\phi(Y+UT)\right]\delta\tilde{\Omega}\nonumber\\
&+\left[\frac{\chi T}{\Omega}\left(\Omega-\frac{1}{2\mu}\frac{\hat{\Upsilon}}{\Omega}\right)+\partial_\phi\left((Y+UT)\left(\Omega+\frac{1}{2\mu}\frac{\hat{\Upsilon}}{\Omega}\right)\right)\right]\delta P\Bigg\}.
\end{align}
To make the integrable slicing explicit, we introduce the following redefinitions of the symmetry parameters:
\begin{align}
\widehat Y&:=Y+UT,\\
\widehat W&:=W-\Gamma T-\widehat Y\,\partial_\phi P+2\partial_\phi\widehat Y,\\
\widehat T&:=\frac{\chi T}{\Omega}\left(\Omega-\frac{1}{2\mu}\frac{\hat{\Upsilon}}{\Omega}\right)+\partial_\phi\left[\widehat Y\left(\Omega+\frac{1}{2\mu}\frac{\hat{\Upsilon}}{\Omega}\right)\right].
\end{align}
In terms of these redefined parameters (noting that $\widehat{Y}=\widetilde{Y}$), the surface-charge variation takes the compact form
\begin{equation}
\label{eq:TMG_VCT_charge_hat_parameters}
\slashed{\delta}Q_{\mathrm{VCT}}(\xi)\approx\frac{1}{16\pi G}\int_0^{2\pi}\dd\phi\,\left(\widehat Y\,\delta\tilde{\Upsilon}+\widehat W\,\delta\tilde{\Omega}+\widehat T\,\delta P\right).
\end{equation}
In this slicing, we choose
\begin{equation}
\delta\widehat Y=0,\qquad \delta\widehat T=0,\qquad \delta\widehat W=0.
\end{equation}
The surface-charge variation therefore becomes an exact one-form on the solution phase space, and the corresponding integrable surface charge is obtained as
\begin{equation}
\label{eq:TMG_VCT_integrable_charge}
Q_{\mathrm{VCT}}^{\mathrm{I}}(\xi)=\frac{1}{16\pi G}\int_0^{2\pi}\dd\phi\,\left(\widehat Y\,\tilde{\Upsilon}+\widehat W\,\tilde{\Omega}+\widehat T\,P\right),
\end{equation}
up to a field-independent reference constant. Thus, the VCT sector admits an integrable slicing of the solution phase space, in which the surface-charge variation is integrable and the associated charge is explicitly determined.

\subsection{Frobenius Integrability in the NVCT Sector}
\label{subsec:TMG_NVCT_Frobenius}

We now extend the Frobenius integrability analysis to the full non-vanishing Cotton tensor (NVCT) sector of TMG, where $T_{\mu\nu} := R_{\mu\nu} + \frac{2}{l^2} g_{\mu\nu} \neq 0$ while the TMG equations of motion remain satisfied. In contrast to the VCT sector of Subsection~\ref{subsec:TMG_VCT_Frobenius}, the NVCT solution phase space carries a fourth independent boundary function corresponding to the bulk chiral massive graviton mode passing through the null hypersurface, which enters the charge variation~\eqref{eq:TMG_NVCT_charge_YTW_form} via $-N\,\delta\Omega$. From Eq.~\eqref{eq:TMG_NVCT_charge_YTW_form}, the NVCT charge-aspect one-forms are
\begin{align}
    \beta_1^{\mathrm{NVCT}}&:=\delta\tilde{\Upsilon}_{\mathrm{NVCT}}-\partial_\phi P\,\delta\tilde{\Omega}-\left(\Omega+\frac{1}{2\mu}\frac{\hat{\Upsilon}}{\Omega}\right)\partial_\phi\delta P-2\partial_\phi\delta\tilde{\Omega},\label{eq:TMG_NVCT_beta1}\\
    \beta_2^{\mathrm{NVCT}}&:=U\left(\delta\tilde{\Upsilon}_{\mathrm{NVCT}}-\partial_\phi P\,\delta\tilde{\Omega}\right)+\gamma_{\mathrm{NVCT}}\,\delta P-U\left(\Omega+\frac{1}{2\mu}\frac{\hat{\Upsilon}}{\Omega}\right)\partial_\phi\delta P\nonumber\\
    &\qquad+\left(2\kappa+\frac{U\partial_\phi\eta}{\eta}-\frac{\partial_v\eta}{\eta}\right)\delta\tilde{\Omega}-2U\partial_\phi\delta\tilde{\Omega}-N\,\delta\Omega
    =U\,\beta_1^{\mathrm{NVCT}}+\gamma_{\mathrm{NVCT}}\,\delta P-\Gamma\,\delta\tilde{\Omega}-N\,\delta\Omega,\label{eq:TMG_NVCT_beta2}\\
    \beta_3^{\mathrm{NVCT}}&:=\delta\tilde{\Omega},\label{eq:TMG_NVCT_beta3}
\end{align}
with the same coefficient functions as in Eq.~\eqref{eq:TMG_VCT_mu_YTW},
\begin{equation}
\label{eq:TMG_NVCT_mu_YTW}
    \mu_{\mathrm{NVCT}}^1(\xi):=\frac{Y}{16\pi G}, \qquad \mu_{\mathrm{NVCT}}^2(\xi):=\frac{T}{16\pi G}, \qquad \mu_{\mathrm{NVCT}}^3(\xi):=\frac{W}{16\pi G},
\end{equation}
so that the charge variation assumes the geometric decomposition
\begin{equation}
\label{eq:TMG_NVCT_geometric_decomposition}
    \slashed{\delta}Q_{\mathrm{NVCT}}(\xi)\approx\int_0^{2\pi}\dd\phi\,\mu_{\mathrm{NVCT}}^a(\xi)\,\beta_a^{\mathrm{NVCT}},
\end{equation}
with $a$ summed over $a=1,2,3$. Using Eq.~\eqref{eq:TMG_Omega_Upsilon_identity}, $[\delta,\partial_\phi]=0$, and $\delta^2=0$, we find
\begin{align}
    \delta\beta_1^{\mathrm{NVCT}}&=-\partial_\phi\delta P\curlywedge\delta\tilde{\Omega}-\delta\left(\Omega+\frac{1}{2\mu}\frac{\hat{\Upsilon}}{\Omega}\right)\curlywedge\partial_\phi\delta P=0,\label{eq:TMG_NVCT_dbeta1}\\
    \delta\beta_2^{\mathrm{NVCT}}&=\delta U\curlywedge\beta_1^{\mathrm{NVCT}}+\delta\gamma_{\mathrm{NVCT}}\curlywedge\delta P-\delta\Gamma\curlywedge\delta\tilde{\Omega}-\delta N\curlywedge\delta\Omega,\label{eq:TMG_NVCT_dbeta2}\\
    \delta\beta_3^{\mathrm{NVCT}}&=0.\label{eq:TMG_NVCT_dbeta3}
\end{align}
Notice that, as in the VCT sector, solving Eq.~\eqref{eq:TMG_NVCT_beta2} for $\delta P$ (on the patch $\gamma_{\mathrm{NVCT}}\neq 0$) yields
\begin{equation}
    \delta P=\frac{1}{\gamma_{\mathrm{NVCT}}}\Bigl(\beta_2^{\mathrm{NVCT}}-U\,\beta_1^{\mathrm{NVCT}}+\Gamma\,\beta_3^{\mathrm{NVCT}}+N\,\delta\Omega\Bigr),
\end{equation}
and substituting this into Eq.~\eqref{eq:TMG_NVCT_dbeta2} directly realizes the Cartan decomposition~\eqref{eq:SPS_Cartan_structure},
\begin{equation}
    \delta\beta_a^{\mathrm{NVCT}}=(A_{\mathrm{NVCT}})_a{}^b\curlywedge\beta_b^{\mathrm{NVCT}}+F_a^{\mathrm{NVCT}},
\end{equation}
with $(A_{\mathrm{NVCT}})_1{}^b=(A_{\mathrm{NVCT}})_3{}^b=0$, $F_1^{\mathrm{NVCT}}=F_3^{\mathrm{NVCT}}=0$,
\begin{equation}
\label{eq:TMG_NVCT_connection_NVCT}
    (A_{\mathrm{NVCT}})_2{}^1=\gamma_{\mathrm{NVCT}}\,\delta\!\left(\frac{U}{\gamma_{\mathrm{NVCT}}}\right), \qquad (A_{\mathrm{NVCT}})_2{}^2=\delta\ln|\gamma_{\mathrm{NVCT}}|, \qquad (A_{\mathrm{NVCT}})_2{}^3=-\gamma_{\mathrm{NVCT}}\,\delta\!\left(\frac{\Gamma}{\gamma_{\mathrm{NVCT}}}\right),
\end{equation}
and a non-vanishing torsion two-form in the $T$-sector:
\begin{equation}
\label{eq:TMG_NVCT_torsion_NVCT}
    F_2^{\mathrm{NVCT}}=-\gamma_{\mathrm{NVCT}}\,\delta\!\left(\frac{N}{\gamma_{\mathrm{NVCT}}}\right)\curlywedge\delta\Omega.
\end{equation}

The corresponding charge-aspect volume form is
\begin{equation}
\label{eq:TMG_NVCT_volume_form}
    \mathcal{B}_{\mathrm{NVCT}}:=\beta_1^{\mathrm{NVCT}}\curlywedge\beta_2^{\mathrm{NVCT}}\curlywedge\beta_3^{\mathrm{NVCT}}.
\end{equation}
Substituting Eqs.~\eqref{eq:TMG_NVCT_beta1}--\eqref{eq:TMG_NVCT_beta3} into Eq.~\eqref{eq:TMG_NVCT_volume_form} yields
\begin{align}
\label{eq:TMG_NVCT_volume_form_explicit}
\mathcal{B}_{\mathrm{NVCT}}&=\Bigg[\delta\tilde{\Upsilon}_{\mathrm{NVCT}}-\Omega\left(1+\frac{\hat{\Upsilon}}{2\mu\Omega^2}\right)\partial_\phi\delta P-2\,\partial_\phi\delta\tilde{\Omega}\Bigg]\curlywedge\Big(\gamma_{\mathrm{NVCT}}\,\delta P-N\,\delta\Omega\Big)\curlywedge\delta\tilde{\Omega}\nonumber\\
&=\beta_1^{\mathrm{NVCT}}\curlywedge\Big(\gamma_{\mathrm{NVCT}}\,\delta P-N\,\delta\Omega\Big)\curlywedge\delta\tilde{\Omega}.
\end{align}

Because $\delta\beta_1^{\mathrm{NVCT}}=0$ and $\delta\beta_3^{\mathrm{NVCT}}=0$, the first and third Frobenius conditions are again satisfied identically:
\begin{align}
    \delta\beta_1^{\mathrm{NVCT}}\curlywedge\mathcal{B}_{\mathrm{NVCT}}&=0,\label{eq:TMG_NVCT_Frobenius1}\\
    \delta\beta_3^{\mathrm{NVCT}}\curlywedge\mathcal{B}_{\mathrm{NVCT}}&=0.\label{eq:TMG_NVCT_Frobenius3}
\end{align}
For the second condition, all $\delta U\curlywedge\beta_1^{\mathrm{NVCT}}$ and $-\delta\Gamma\curlywedge\delta\tilde{\Omega}$ terms in Eq.~\eqref{eq:TMG_NVCT_dbeta2} vanish against $\beta_1^{\mathrm{NVCT}}$ and $\delta\tilde{\Omega}$ in $\mathcal{B}_{\mathrm{NVCT}}$, leaving only the cross-terms (equivalently $\delta\beta_2^{\mathrm{NVCT}}\curlywedge\mathcal{B}_{\mathrm{NVCT}}=F_2^{\mathrm{NVCT}}\curlywedge\mathcal{B}_{\mathrm{NVCT}}$):
\begin{equation}
\label{eq:TMG_NVCT_Frobenius2}
\delta\beta_2^{\mathrm{NVCT}}\curlywedge\mathcal{B}_{\mathrm{NVCT}}
=F_2^{\mathrm{NVCT}}\curlywedge\mathcal{B}_{\mathrm{NVCT}}
=-\gamma_{\mathrm{NVCT}}^2\,\delta\!\left(\frac{N}{\gamma_{\mathrm{NVCT}}}\right)\curlywedge\beta_1^{\mathrm{NVCT}}\curlywedge\delta P\curlywedge\delta\Omega\curlywedge\delta\tilde{\Omega}\neq 0.
\end{equation}

Thus, in the presence of a non-vanishing chiral massive news ($N\neq 0$, i.e.\ $T_{ll}\neq 0$), the second Frobenius condition is \emph{violated}. Geometrically, although the symmetry generators $(Y,T,W)$ give only $n=3$ charge-aspect one-forms, the NVCT solution space carries four independent boundary functions (together with their $\phi$-derivatives), so $\delta N$ and $\delta\Omega$ span directions transverse to the rank-three coframe $\{\beta_a^{\mathrm{NVCT}}\}$ (with $\delta\Omega$ independent of $\delta\tilde{\Omega}$ at finite $\mu$ due to $\Upsilon$ and $\partial_\phi\Omega$ in Eq.~\eqref{hat-Omega-tilde-Upsilon-def}, and $\delta(N/\gamma_{\mathrm{NVCT}})$ independent of the remaining variables via $T_{ll}$) and generate the non-vanishing 5-form~\eqref{eq:TMG_NVCT_Frobenius2}. Since $N$ is linearly independent of $\tilde{\Upsilon}_{\mathrm{NVCT}}$, $P$, $\tilde{\Omega}$, and $\Omega$, the distribution spanned by $\{\beta_1^{\mathrm{NVCT}},\beta_2^{\mathrm{NVCT}},\beta_3^{\mathrm{NVCT}}\}$ is non-involutive, and no invertible field-dependent redefinition of $(Y,T,W)$ can render all three surface-charge variations simultaneously integrable.

Nevertheless, applying the same integration by parts in $\phi$ as in Subsection~\ref{subsec:TMG_VCT_Frobenius}, we can isolate the integrable part from the physical flux. Introducing the redefined parameters
\begin{align}
\widehat Y&:=Y+UT,\\
\widehat W&:=W-\Gamma T-\widehat Y\,\partial_\phi P+2\partial_\phi\widehat Y,\\
\widehat T_{\mathrm{NVCT}}&:=\gamma_{\mathrm{NVCT}}\,T+\partial_\phi\left[\widehat Y\left(\Omega+\frac{1}{2\mu}\frac{\hat{\Upsilon}}{\Omega}\right)\right],
\end{align}
the NVCT surface-charge variation becomes
\begin{equation}
\label{eq:TMG_NVCT_charge_hat_parameters}
\slashed{\delta}Q_{\mathrm{NVCT}}(\xi)\approx\frac{1}{16\pi G}\int_0^{2\pi}\dd\phi\,\left(\widehat Y\,\delta\tilde{\Upsilon}_{\mathrm{NVCT}}+\widehat W\,\delta\tilde{\Omega}+\widehat T_{\mathrm{NVCT}}\,\delta P-T N\,\delta\Omega\right).
\end{equation}
In the slicing where
\begin{equation}
\delta\widehat Y=0,\qquad \delta\widehat W=0,\qquad \delta\widehat T_{\mathrm{NVCT}}=0,
\end{equation}
the charge variation decomposes into an integrable piece and a non-integrable flux contribution,
\begin{equation}
\label{eq:TMG_NVCT_integrable_flux_split}
\slashed{\delta}Q_{\mathrm{NVCT}}(\xi)\approx\delta Q_{\mathrm{NVCT}}^{\mathrm{I}}(\xi)+\mathcal{F}_{\mathrm{NVCT}}(\xi),
\end{equation}
where
\begin{align}
Q_{\mathrm{NVCT}}^{\mathrm{I}}(\xi)&=\frac{1}{16\pi G}\int_0^{2\pi}\dd\phi\,\left(\widehat Y\,\tilde{\Upsilon}_{\mathrm{NVCT}}+\widehat W\,\tilde{\Omega}+\widehat T_{\mathrm{NVCT}}\,P\right),\label{eq:TMG_NVCT_integrable_charge}\\
\mathcal{F}_{\mathrm{NVCT}}(\xi)&=-\frac{1}{16\pi G}\int_0^{2\pi}\dd\phi\,T N\,\delta\Omega
=-\frac{1}{16\pi G}\int_0^{2\pi}\dd\phi\,\frac{\widehat T_{\mathrm{NVCT}}-\partial_\phi\left[\widehat Y\left(\Omega+\frac{1}{2\mu}\frac{\hat{\Upsilon}}{\Omega}\right)\right]}{\gamma_{\mathrm{NVCT}}}\,N\,\delta\Omega.\label{eq:TMG_NVCT_flux}
\end{align}
Hence, in agreement with the chiral massive news analysis \cite{Adami:2021sko}, the two charge aspects associated with $Y$ and $W$ (equivalently $\widetilde{Y}$ and $\widetilde{W}$ in the algebraic slicing) remain integrable in the NVCT sector, whereas the $T$-sector suffers from a non-integrable flux $\mathcal{F}_{\mathrm{NVCT}}(\xi)$ governed by $N$ (corresponding directly to the non-zero torsion~\eqref{eq:TMG_NVCT_torsion_NVCT} via~\eqref{eq:SPS_flux_summary}, and mixing into $\widehat{Y}$ in the integrated $(\widehat{Y},\widehat{W},\widehat{T}_{\mathrm{NVCT}})$ slicing via $T$ in Eq.~\eqref{eq:TMG_NVCT_flux}). The Frobenius condition~\eqref{eq:TMG_NVCT_Frobenius2} and $F_2^{\mathrm{NVCT}}=0$ are restored---and the flux vanishes---if and only if $N=0$ (equivalently $T_{ll}=0$), in which case Eqs.~\eqref{eq:TMG_NVCT_charge_hat_parameters}--\eqref{eq:TMG_NVCT_flux} reduce smoothly to the integrable VCT result~\eqref{eq:TMG_VCT_charge_hat_parameters}--\eqref{eq:TMG_VCT_integrable_charge} (up to the remaining Cotton corrections encoded in $T_{\phi\phi}$ and $T_{l\phi}$). Moreover, by the homogeneous transformation law~\eqref{eq:TMG_NVCT_delta_N}, the non-radiative condition $N=0$---and hence the vanishing of both the SPS torsion $F_2^{\mathrm{NVCT}}$ and the flux $\mathcal{F}_{\mathrm{NVCT}}(\xi)$---is preserved by all residual symmetries~\eqref{eq:null_boundary_symmetry_generator}, confirming that genuine flux can neither be generated nor eliminated by boundary diffeomorphisms. In this sense, the bulk-mode homogeneity requirement on $N$ and the slicing-independence of the Frobenius torsion condition reinforce each other: because $N$ is a genuine hard bulk degree of freedom rather than a soft boundary mode, the distinction between the involutive (torsion-free) regime and the non-involutive (torsionful) regime is invariant under both spacetime boundary diffeomorphisms and solution-phase-space frame transformations.

%%%%%%%%%%%%%%%%%%%%%%%%%%%%%%%%%%%%%%%%%%%%%%%%%%%%%%%%%%%%%%%%%%%%%%%%
\section{Discussion and Outlook}
\label{sec:discussion}

In this paper, we have examined the integrability of null-boundary surface charges in three-dimensional Topologically Massive Gravity through the lens of solution-phase-space geometry. Rather than assuming an integrable slicing from the outset, we kept the surface-charge variations in the original boundary-symmetry parametrization and treated the resulting charge-aspect one-forms as a local geometric coframe on the solution space. Applying the Cartan structure decomposition and the dual-Frobenius integrability criterion of \cite{Golshani:2026lvc} enabled us to address our central question directly: even in a higher-derivative theory where slicing freedom/ambiguity and corner symplectic ambiguities intertwine, the dual-Frobenius test cleanly separates frame artifacts from true bulk radiation. Across both branches of the near-boundary solution space, the geometry of the charge distribution draws a sharp line between the non-radiative sector---whose apparent non-integrability is purely a slicing effect---and the generic radiative sector, where a propagating massive graviton creates an irreducible obstruction to integrability.

In the non-radiative vanishing-Cotton-tensor sector, the theory carries no local bulk degrees of freedom, yet the charge variations still fail the naive Wald--Zoupas closure test in the original symmetry-parameter basis. Our geometric analysis clarifies why this failure is not physically problematic: the charge distribution remains completely involutive, meaning that the non-closure is encoded entirely in a flat, pure-gauge connection on the solution space. An explicit invertible frame transformation removes this ``fake flux'' pointwise and yields an exact local coframe, after which a simple angular integration by parts reproduces the integrable charge parametrization of \cite{Adami:2021sko}. Thus, all apparent flux in this sector is a coordinate artifact on the phase space rather than a physical flow across the null boundary.

Once the Cotton tensor is turned on in the generic NVCT sector, the physical picture changes qualitatively. While two of the boundary charge sectors remain closed and integrable, the time-translation sector encounters a genuine obstruction whenever the chiral massive news is non-vanishing. Geometrically, the extra propagating degree of freedom introduces transverse directions on the solution space that violate the Frobenius involutivity condition and generate a non-zero phase-space torsion two-form. No invertible redefinition of the symmetry parameters can remove this torsion; it disappears if and only if the chiral massive news vanishes. Furthermore, the symmetry-variation law~\eqref{eq:TMG_NVCT_delta_N} confirms that this news transforms strictly homogeneously under all residual null-boundary diffeomorphisms---unlike soft boundary modes, which pick up inhomogeneous derivative shifts. Because boundary symmetries can neither excite nor erase the chiral massive news, the torsion-free locus is diffeomorphism-invariant, securing the identification of this torsion obstruction with a genuine hard bulk graviton flux.

Our derivation also underscores two broader structural lessons for higher-derivative gravitational theories. First, the applicability of the SPS coframe and Frobenius framework restricts $Y^{\mu\nu}$ to the admissible class that removes $\partial_v$ derivatives of the symmetry parameters (which already excludes $Y=0$ in TMG) and produces linearly independent charge aspects ($\mathcal{B}\neq 0$). Since $Y^{\mu\nu}$ enters the SPS purely as a field-space one-form---independently of spacetime covariance, which plays a role only when deriving the charges in Section~\ref{sec:TMG}---the Frobenius test works identically across this admissible class (and remains slicing-independent at fixed $Y$). Within this class, an unadapted $Y$-term can still leave extraneous corner variations that obscure the involutivity of the non-radiative branch, whereas the adapted $Y$-term yields a clean set of charge aspects without modifying the bulk dynamics. Second, while an algebraic rotation of the coframe suffices to reach an exact charge basis pointwise along the boundary circle, arriving at the simplest integrated charge basis of \cite{Adami:2021sko} relies on angular integration by parts that shifts spatial derivatives onto the symmetry parameters. Extending the local coframe formalism of \cite{Golshani:2026lvc} to incorporate derivative-valued frame transformations on the boundary circle would unify pointwise and integrated slicings under a single geometric umbrella.

Several promising directions emerge from this work:
\begin{itemize}
    \item \textbf{Thermodynamic perspective, entropy production, and the Second Law:} It is natural to ask whether the non-integrable obstruction appearing on the right-hand side of the Frobenius condition---controlled here by the phase-space torsion two-form and the associated flux---has a direct thermodynamic meaning in terms of \emph{entropy production} and the \emph{Second Law of Thermodynamics}. In the null-surface thermodynamics of Einstein gravity and TMG \cite{Adami:2021kvx,Taghiloo:2022hxc,Adami:2023fbm}, a generic null boundary behaves as an open thermodynamic system out of thermal equilibrium whenever bulk radiation crosses it, and recent works \cite{Shajiee:2025tln,Shajiee:2026dyn,Shajiee:2026who,Shajiee:2026gtc} have shown how dynamical gravitational entropy can be defined from non-integrable surface-charge variations along a physical boundary clock so as to obey a pointwise Second Law. From the thermodynamic viewpoint, the failure of Frobenius involutivity mirrors the appearance of inexact heat exchange and irreversible internal entropy production in non-equilibrium thermodynamics: when the torsion vanishes, an integrable slicing exists in which the charge variations reduce to exact state-function differentials (resembling reversible quasi-static shifts), whereas a non-zero torsion prevents global integrability across the solution space and, upon contraction with the physical evolution flow along the null boundary, is expected to feed directly into the irreversible entropy-production rate. Establishing this precise link in TMG---and testing how the chiral massive news and Cotton corrections enter local positivity and the Second Law---is an exciting avenue for future study.
    \item \textbf{Null-boundary memory and SPS torsion:} Since $T_{ll}\neq 0$ in the NVCT branch is sourced by the chiral massive news $N$, a finite pulse of massive gravitons crossing $\mathcal{N}$ between two non-radiative ($N=0$) configurations drives a permanent shift $\Delta\Omega$ (expansion/area memory) via Eqs.~\eqref{eq:TMG_Tll_def} and~\eqref{eq:TMG_NVCT_defs}, analogous to the null-boundary memory of four-dimensional general relativity~\cite{Adami:2021nnf} (see also~\cite{Adami:2021sko}). Geometrically, the SPS torsion $F_2^{\mathrm{NVCT}} = -\gamma_{\mathrm{NVCT}}\,\delta(N/\gamma_{\mathrm{NVCT}})\curlywedge\delta\Omega$ pairs the radiative news directly with the conjugate memory variable $\Omega$ and measures the phase-space anholonomy connecting distinct torsion-free ($F_2^{\mathrm{NVCT}}=0$) boundary states across a radiative pulse. Exploring the connection to the bulk--boundary symplectic analysis of~\cite{Adami:2023wbe} in TMG is a natural separate problem that applies at finite $\mathrm{AdS}_3$ radius without taking a flat-space limit.
    \item \textbf{Modified charge algebras and central extensions:} In the NVCT sector, it would be illuminating to connect the explicit phase-space torsion two-form directly to the modified Barnich--Troessaert charge bracket \cite{Barnich:2011mi,Adami:2021sko} and to understand how torsion modifies field-dependent central extensions and cocycle conditions in the boundary symmetry algebra.
    \item \textbf{Special couplings and flat-space limits:} Applying the same Frobenius diagnostic at the chiral point $\mu l = 1$ \cite{Li:2008dq}, or in the flat-space limit $l\to\infty$ (cf.~\cite{Taghiloo:2024ewx}) would clarify how the rank of the charge distribution, the chiral massive news, and the phase-space torsion behave in degenerate or ultra-relativistic regimes.
    \item \textbf{General massive gravities and four-dimensional radiation:} Carrying out an analogous geometric analysis for parity-even or generalized three-dimensional massive gravities \cite{Bergshoeff:2009hq,Bergshoeff:2009aq,Afshar:2014ffa,Ozkan:2018cxj,Geiller:2020edh} would test its universality across higher-curvature theories. Moreover, since TMG isolates a single chiral propagating mode, its NVCT sector provides a clean three-dimensional laboratory for four-dimensional general relativity \cite{Adami:2021nnf,Chandrasekaran:2020wwn,Freidel:2021cbc}---including fluctuating null boundaries \cite{Adami:2024gdx,Ciambelli:2024vhy}---where understanding how multi-component gravitational news tensors populate the phase-space torsion remains an important open problem.
\end{itemize}

%%%%%%%%%%%%%%%%%%%%%%%%%%%%%%%%%%%%%%%%%%%%%%%%%%%%%%%%%%%%%%%%%%%%%%%%
\section*{Acknowledgements}
%%%%%%%%%%%%%%%%%%%%%%%%%%%%%%%%%%%%%%%%%%%%%%%%%%%%%%%%%%%%%%%%%%%%%%%%%%%%%%%%%%%%%%%
I would like to express my gratitude to Shahin Sheikh-Jabbari, Vahid Taghiloo, and Mohammad Hassan Vahidinia for their guidance, inspiring discussions, and valuable comments on this work. I gratefully acknowledge financial support from the Iran National Science Foundation (INSF) under project No.~4034934.
%%%%%%%%%%%%%%%%%%%%%%%%%%%%%%%%%%%%%%%%%%
\appendix
\section{Covariance and Curl-Independence of the Chern--Simons Charge Potential}
\label{app:CS_covariance}

In this appendix, we verify explicitly two properties used in Subsection~\ref{subsec:TMG_surface_charges}: (i) independence of the Lee--Wald symplectic current~\eqref{eq:TMG_LW_current_exact} from the curl freedom in $\Xi^\mu_\xi[g]$, and (ii) cancellation of all non-covariant connection pieces in the Chern--Simons surface-charge potential~\eqref{eq:TMG_charge_CS}.

\paragraph{Independence of the curl freedom/ambiguity.}
Eq.~\eqref{eq:TMG_L_quasi_inv} determines $\Xi^\mu_\xi[g]$ only up to adding an identically conserved curl,
\[
\Xi^\mu_\xi[g] \longrightarrow \Xi^\mu_\xi[g] + \partial_\nu X^{\mu\nu}_\xi[g],
\qquad
X^{\mu\nu}_\xi = -X^{\nu\mu}_\xi.
\]
Since $\Pi^\mu_\xi$ depends only on $\Theta^\mu$ and $[\delta,\partial_\nu]=0$, Eqs.~\eqref{eq:TMG_Noether_current}--\eqref{eq:TMG_Noether_current_conservation} and~\eqref{eq:TMG_Xi_Pi_identity} induce
\begin{align*}
J^\mu_\xi &\longrightarrow J^\mu_\xi - \partial_\nu X^{\mu\nu}_\xi
\qquad\Longrightarrow\qquad
K^{\mu\nu}_\xi \longrightarrow K^{\mu\nu}_\xi - X^{\mu\nu}_\xi, \\
\partial_\nu\Sigma^{\mu\nu}_\xi &\longrightarrow \partial_\nu\Bigl(\Sigma^{\mu\nu}_\xi + \delta X^{\mu\nu}_\xi - X^{\mu\nu}_{\delta\xi}\Bigr)
\qquad\Longrightarrow\qquad
\Sigma^{\mu\nu}_\xi \longrightarrow \Sigma^{\mu\nu}_\xi + \delta X^{\mu\nu}_\xi - X^{\mu\nu}_{\delta\xi}.
\end{align*}
Substituting these shifts into the combination appearing in Eq.~\eqref{eq:TMG_LW_current_exact} (with $\Theta^\nu[\delta g;g]$ unchanged) yields
\begin{align*}
\delta K^{\mu\nu}_\xi - K^{\mu\nu}_{\delta\xi} + \Sigma^{\mu\nu}_\xi
&\longrightarrow \delta\bigl(K^{\mu\nu}_\xi - X^{\mu\nu}_\xi\bigr) - \bigl(K^{\mu\nu}_{\delta\xi} - X^{\mu\nu}_{\delta\xi}\bigr) + \bigl(\Sigma^{\mu\nu}_\xi + \delta X^{\mu\nu}_\xi - X^{\mu\nu}_{\delta\xi}\bigr) \\
&= \delta K^{\mu\nu}_\xi - K^{\mu\nu}_{\delta\xi} + \Sigma^{\mu\nu}_\xi,
\end{align*}
so any $X^{\mu\nu}_\xi$ contribution cancels identically.

\paragraph{Cancellation of non-covariant terms in the Chern--Simons charge potential.}
While the Einstein--Hilbert part of Eq.~\eqref{eq:TMG_LW_current_exact} reproduces the standard Lee--Wald potential $Q^{\mu\nu}_{\mathrm{GR}}$ in Eq.~\eqref{eq:TMG_charge_GR}, the individual Chern--Simons pieces in $\delta K^{\mu\nu}_\xi - K^{\mu\nu}_{\delta\xi} + 2\xi^{[\mu}\Theta^{\nu]}[\delta g;g] + \Sigma^{\mu\nu}_\xi[\delta g;g]$ are not separately covariant. Using the metric-independence of the tensor density $\sqrt{-g}\,\epsilon^{\mu\nu\lambda}$, we evaluate each piece step by step:
\begin{enumerate}
    \item \emph{Noether potential contribution:} From Eq.~\eqref{eq:TMG_Noether_potential}, the Chern--Simons part of $K^{\mu\nu}_\xi$ is
    \[
    K^{\mu\nu}_{\xi,\mathrm{CS}}[g] = \frac{\sqrt{-g}}{32\pi G\mu}\epsilon^{\mu\nu\lambda}\left(-4S_{\lambda\alpha}\xi^\alpha + \Gamma^\alpha_{\lambda\beta}\nabla_\alpha\xi^\beta\right).
    \]
    Subtracting $K^{\mu\nu}_{\delta\xi,\mathrm{CS}}$ removes all variations acting on $\xi^\alpha$, leaving $\delta$ acting on the metric and connection at fixed $\xi$. Using
    \[
    \left.\delta(\nabla_\alpha\xi^\beta)\right|_{\delta\xi=0} = \delta\bigl(\partial_\alpha\xi^\beta + \Gamma^\beta_{\alpha\sigma}\xi^\sigma\bigr)_{\delta\xi=0} = \delta\Gamma^\beta_{\alpha\sigma}\xi^\sigma,
    \]
    we find
    \[
    \delta K^{\mu\nu}_{\xi,\mathrm{CS}} - K^{\mu\nu}_{\delta\xi,\mathrm{CS}}
    = \frac{\sqrt{-g}}{32\pi G\mu}\epsilon^{\mu\nu\lambda}\left(-4\,\delta S_{\lambda\alpha}\,\xi^\alpha + \delta\Gamma^\alpha_{\lambda\beta}\nabla_\alpha\xi^\beta + \Gamma^\alpha_{\lambda\beta}\,\delta\Gamma^\beta_{\alpha\sigma}\xi^\sigma\right).
    \]

    \item \emph{Symplectic-potential contribution:} In Eq.~\eqref{eq:TMG_symplectic_potential}, using $\epsilon^{\lambda\nu\rho} = \epsilon^{\nu\rho\lambda}$ and replacing $R^\alpha{}_\lambda$ by $S^\alpha{}_\lambda + \frac{1}{4}R\,\delta^\alpha_\lambda$ (since $\epsilon^{\nu\rho\alpha}h_{\alpha\rho}=0$ by symmetry of $h_{\alpha\rho} := \delta g_{\alpha\rho}$), the Chern--Simons part of $\Theta^\nu$ reads
    \[
    \Theta^\nu_{\mathrm{CS}}[\delta g;g] = \frac{\sqrt{-g}}{32\pi G\mu}\epsilon^{\nu\rho\lambda}\left(\Gamma^\alpha_{\lambda\beta}\,\delta\Gamma^\beta_{\rho\alpha} - 2S^\alpha{}_\lambda h_{\alpha\rho}\right).
    \]
    In three dimensions, any totally antisymmetric four-index object vanishes identically:
    \[
    4\,\xi^{[\mu}\epsilon^{\nu\rho\lambda]} = \xi^\mu\epsilon^{\nu\rho\lambda} - \xi^\nu\epsilon^{\mu\rho\lambda} + \xi^\rho\epsilon^{\mu\nu\lambda} - \xi^\lambda\epsilon^{\mu\nu\rho} = 0
    \qquad\Longrightarrow\qquad
    2\xi^{[\mu}\epsilon^{\nu]\rho\lambda} = -\xi^\rho\epsilon^{\mu\nu\lambda} + \xi^\lambda\epsilon^{\mu\nu\rho}.
    \]
    Applying this identity to the connection piece of $2\xi^{[\mu}\Theta^{\nu]}_{\mathrm{CS}}$ yields
    \begin{align*}
    \bigl(2\xi^{[\mu}\epsilon^{\nu]\rho\lambda}\bigr)\Gamma^\alpha_{\lambda\beta}\,\delta\Gamma^\beta_{\rho\alpha}
    &= -\xi^\rho\epsilon^{\mu\nu\lambda}\Gamma^\alpha_{\lambda\beta}\,\delta\Gamma^\beta_{\rho\alpha} + \xi^\lambda\epsilon^{\mu\nu\rho}\Gamma^\alpha_{\lambda\beta}\,\delta\Gamma^\beta_{\rho\alpha} \\
    &= -\xi^\rho\epsilon^{\mu\nu\lambda}\Gamma^\alpha_{\lambda\beta}\,\delta\Gamma^\beta_{\rho\alpha} + \xi^\rho\epsilon^{\mu\nu\lambda}\Gamma^\beta_{\rho\alpha}\,\delta\Gamma^\alpha_{\lambda\beta} \\
    &= \epsilon^{\mu\nu\lambda}\left(-\Gamma^\alpha_{\lambda\beta}\,\delta\Gamma^\beta_{\alpha\sigma}\xi^\sigma + \delta\Gamma^\alpha_{\lambda\beta}\,\Gamma^\beta_{\alpha\sigma}\xi^\sigma\right),
    \end{align*}
Similarly, the Schouten piece simplifies to
    \begin{align*}
    \bigl(2\xi^{[\mu}\epsilon^{\nu]\rho\lambda}\bigr)\bigl(-2S^\alpha{}_\lambda h_{\alpha\rho}\bigr)
    &= 2\xi^\rho\epsilon^{\mu\nu\lambda}S^\alpha{}_\lambda h_{\alpha\rho} - 2\xi^\lambda\epsilon^{\mu\nu\rho}S^\alpha{}_\lambda h_{\alpha\rho} \\
    &= 2\epsilon^{\mu\nu\lambda}\xi^\beta\left(S_{\alpha\lambda}h_\beta{}^\alpha - S_{\alpha\beta}h_\lambda{}^\alpha\right)
    = -4\,\epsilon^{\mu\nu\lambda}\xi^\beta S_{\alpha[\beta}h_{\lambda]}{}^\alpha.
    \end{align*}
    Combining both parts gives
    \[
    2\xi^{[\mu}\Theta^{\nu]}_{\mathrm{CS}}[\delta g;g]
    = \frac{\sqrt{-g}}{32\pi G\mu}\epsilon^{\mu\nu\lambda}\left(-\Gamma^\alpha_{\lambda\beta}\,\delta\Gamma^\beta_{\alpha\sigma}\xi^\sigma + \delta\Gamma^\alpha_{\lambda\beta}\,\Gamma^\beta_{\alpha\sigma}\xi^\sigma - 4\,\xi^\beta S_{\alpha[\beta}h_{\lambda]}{}^\alpha\right).
    \]

    \item \emph{Total Chern--Simons potential:} Adding these two contributions to $\Sigma^{\mu\nu}_\xi$ in Eq.~\eqref{eq:TMG_Sigma}, the bare $+\Gamma^\alpha_{\lambda\beta}\,\delta\Gamma^\beta_{\alpha\sigma}\xi^\sigma$ term from $\delta K^{\mu\nu}_{\xi,\mathrm{CS}}$ cancels against $-\Gamma^\alpha_{\lambda\beta}\,\delta\Gamma^\beta_{\alpha\sigma}\xi^\sigma$ from $2\xi^{[\mu}\Theta^{\nu]}_{\mathrm{CS}}$, while the remaining $+\delta\Gamma^\alpha_{\lambda\beta}\,\Gamma^\beta_{\alpha\sigma}\xi^\sigma$ piece combines with $\delta\Gamma^\alpha_{\lambda\beta}\,\partial_\alpha\xi^\beta$ in $\Sigma^{\mu\nu}_\xi$ to restore $\nabla_\alpha\xi^\beta = \partial_\alpha\xi^\beta + \Gamma^\beta_{\alpha\sigma}\xi^\sigma$:
    \begin{align*}
    \delta K^{\mu\nu}_{\xi,\mathrm{CS}} - K^{\mu\nu}_{\delta\xi,\mathrm{CS}} + 2\xi^{[\mu}\Theta^{\nu]}_{\mathrm{CS}} + \Sigma^{\mu\nu}_\xi
    &= \frac{\sqrt{-g}}{32\pi G\mu}\epsilon^{\mu\nu\lambda}\Bigl[\delta\Gamma^\alpha_{\lambda\beta}\nabla_\alpha\xi^\beta + \delta\Gamma^\alpha_{\lambda\beta}\bigl(\partial_\alpha\xi^\beta + \Gamma^\beta_{\alpha\sigma}\xi^\sigma\bigr)  \\
    &\hspace{27mm}- 4\,\delta S_{\lambda\alpha}\,\xi^\alpha - 4\,\xi^\beta S_{\alpha[\beta}h_{\lambda]}{}^\alpha\Bigr] \\
    &= \frac{\sqrt{-g}}{8\pi G\mu}\epsilon^{\mu\nu\lambda}\left[\frac{1}{2}\,\delta\Gamma^\alpha_{\lambda\beta}\nabla_\alpha\xi^\beta - \delta S_{\lambda\alpha}\,\xi^\alpha - \xi^\beta S_{\alpha[\beta}h_{\lambda]}{}^\alpha\right]  \\
    &= \frac{1}{\mu}Q^{\mu\nu}_{\mathrm{CS}},
    \end{align*}
    recovering the manifestly covariant expression~\eqref{eq:TMG_charge_CS}.
\end{enumerate}

%%%%%%%%%%%%%%%%%%%%%%%%%%%%%%%%%%%%%%%%%%%%
\apptocmd{\thebibliography}{\justifying}{}{}
\bibliographystyle{fullsort.bst}
\bibliography{reference}
\end{document}